\documentclass[sigconf, nonacm]{acmart}

\usepackage{pvldb}
\usepackage{algorithm}
\usepackage{graphicx}
\newlength{\comparisonplotheight}
\newlength{\comparisonlegendheight}
\usepackage{algpseudocode}

\renewcommand\vldbdoi{XX.XX/XXX.XX}
\renewcommand\vldbpages{XXX-XXX}
\renewcommand\vldbavailabilityurl{https://github.com/xinyueyangiscas/DiagTune} 

\begin{document}
\title{Diagnose Before You Tune: Agentic Bottleneck Diagnosis for Database Tuning}

\author{
Xinyue Yang\textsuperscript{1,2},
Chaozheng Wang\textsuperscript{3},
Chen Zheng\textsuperscript{1,2*},
Heng Zhang\textsuperscript{2},
Yanjun Wu\textsuperscript{2}
}

\affiliation{
\institution{
\textsuperscript{1}University of Chinese Academy of Sciences, Nanjing, China\\
\textsuperscript{2}Institute of Software, Chinese Academy of Sciences, Beijing, China\\
\textsuperscript{3}The Chinese University of Hong Kong, Hong Kong, China
}
\country{}
}

\begin{abstract}

Modern database management systems (DBMSs) expose hundreds of configuration knobs, making effective performance tuning a long-standing challenge. Although recent automated tuning systems have shown promising results, they often search within a predetermined subset of knobs and insufficiently account for changing runtime bottlenecks during tuning. As a result, they may incur unnecessary trial-and-error, prolonging the tuning process and potentially yielding suboptimal performance. In this paper, we propose DiagTune, an agentic database tuning framework built on a diagnose-before-you-tune principle that iteratively diagnose and resolve resource bottlenecks to enhance tuning process. Specifically, we (1) design a structured bottleneck diagnosis mechanism that coordinates specialized large language model (LLM) agents across seven resource categories to distill runtime state into unified evidence documents; (2) develop an adaptive bottleneck selection strategy that balances bottleneck severity estimates, discounted historical reward, and exploration to favor severe bottlenecks while avoiding stagnation on exhausted ones and uncovering under-explored potential; and (3) formulate an evidence-guided recommendation mechanism in which an LLM-based decision agent draws on the selected diagnostic evidence to derive targeted knob adjustments for alleviating the identified bottleneck. Evaluations demonstrate that compared to the state-of-the-art baseline, DiagTune improves performance by 106.72\% and converges 2.3$\times$ faster on average.

\end{abstract}

\maketitle

\vldbtopmatter

\section{Introduction}

Database configuration tuning is critical for workload performance~\cite{zhang2022towards,zhang2023unified,zhan2024knobtune,zhao2023automatic,van2021inquiry}. Modern DBMSs expose hundreds of configuration knobs that control their runtime behavior~\cite{hpo_db_tuning,too_many_knobs}. However, the large number of knobs makes finding effective configurations difficult~\cite{too_many_knobs,sard}. Database administrators (DBAs) traditionally analyze performance, adjust relevant knob settings, and validate their effects through workload execution~\cite{mysql_ps_diagnosis}. This iterative process requires substantial system expertise and repeated manual effort.

To reduce this burden, automatic tuning methods employ Bayesian optimization or reinforcement learning to iteratively explore configurations using performance feedback~\cite{ituned,cdbtune,qtune,hunter,llamatune,cereda2021cgptuner}. Some methods further reduce the configuration space to improve search efficiency~\cite{hunter,llamatune}. Recent work leverages language models to incorporate tuning knowledge from database manuals and community discussions~\cite{dbbert,gptuner,agenttune}. GPTuner uses large language models (LLMs) to refine the search space for Bayesian optimization~\cite{gptuner}. AgentTune employs an agent-based workflow for knob selection, range pruning, and configuration recommendation~\cite{agenttune}. These LLM-based methods improve tuning efficiency by narrowing the configuration space based on initial workload characteristics and refining candidate configurations through execution feedback.

\begin{figure*}[t]
    \centering
    \includegraphics[width=0.9\textwidth]{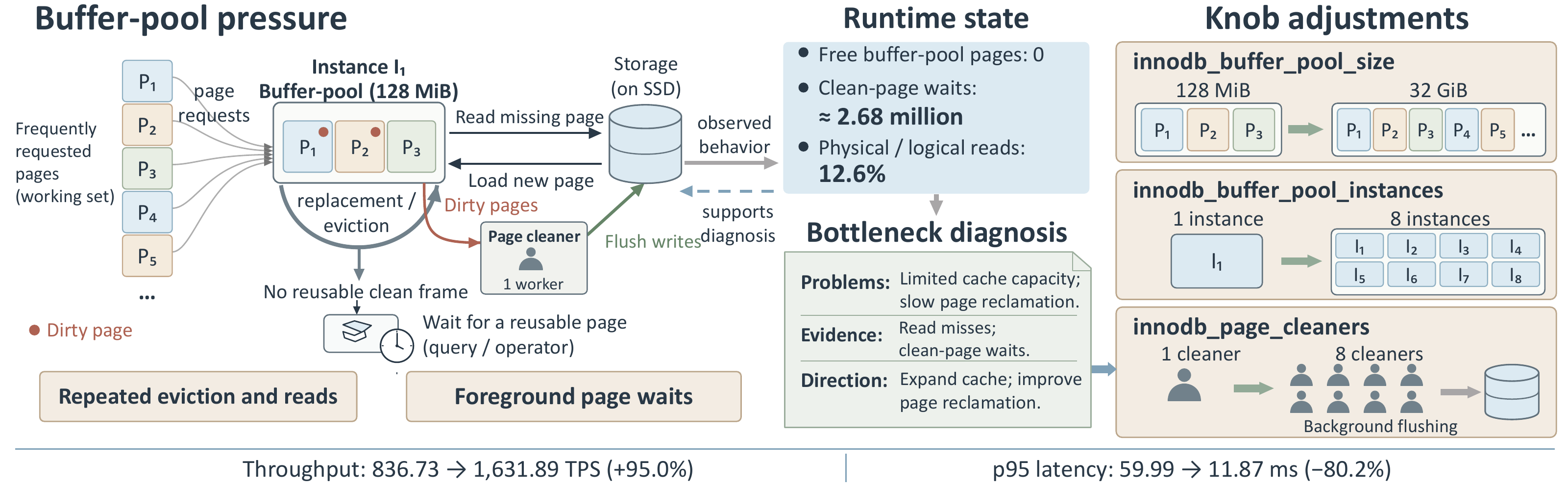}
    \captionsetup{skip=2pt}
    \caption{An example of bottleneck diagnosis and targeted configuration tuning.}
    \label{fig:motivating_example}
    \par\vspace{-2mm}
\end{figure*}

However, statically narrowing the search space neither identifies what limits database performance at a given stage nor tracks how bottlenecks change as tuning progresses. Database performance is directly constrained by resource bottlenecks encountered during workload execution. Serving each request requires resources, and the amount of work required relative to the available processing capacity determines its service time. When concurrent demand exceeds that capacity, requests accumulate and incur additional waiting time. These constraints prolong response time and limit the amount of work completed per unit time~\cite{oracle_performance_overview}. Yet existing tuning methods guide iterative search primarily through end-to-end performance feedback rather than pinpointing the current bottleneck and directing knob adjustments toward it. Moreover, methods that preselect a reduced knob subset anchor the search scope to initial workload characteristics, which primarily correspond to severe bottlenecks present under the initial configuration~\cite{gptuner,agenttune}. As tuning progresses and configuration updates resolve these initial bottlenecks, new bottlenecks emerge and become dominant. When alleviating a newly surfaced bottleneck requires adjustments to excluded knobs, the initially selected subset becomes inadequate, yet subsequent search remains confined to that fixed scope and cannot explore these newly relevant adjustments. These limitations can prolong tuning through repeated configuration trials and restrict achievable performance by leaving relevant bottlenecks unaddressed (Section~\ref{sec:case_study}). This raises a question: if we can identify the bottlenecks currently limiting performance and use this diagnosis to dynamically determine which knobs to adjust and how, can we find higher-performing configurations faster?

\textbf{Motivation.} We argue that configuration tuning should begin by inspecting the underlying resources to diagnose which ones currently constrain performance and why. Runtime state captures the operating conditions of these resources, providing the basis for identifying concrete tuning directions. We therefore propose DiagTune, an agentic database configuration tuning framework that follows a \emph{diagnose before you tune} principle. In each round, it first examines the current runtime state across these resources to pinpoint bottlenecks and derive tuning directions, then guides a configuration decision agent in dynamically generating targeted knob configurations that specify which knobs to modify and their new values.

To illustrate this process, we present an example in which DiagTune diagnoses and alleviates a buffer-pool bottleneck on MySQL (Figure~\ref{fig:motivating_example}). An undersized 128\,MiB buffer pool causes repeated page eviction and storage reads, while delayed dirty-page flushing leaves foreground requests waiting for reusable frames~\cite{mysql_buffer_pool,mysql_buffer_pool_flushing}. These symptoms are reflected in the runtime state, which shows zero free buffer pool pages, approximately 2.68 million clean-page waits, and a physical-to-logical read ratio of 12.6\%. Interpreting these observations together, DiagTune identifies insufficient cache capacity and page-reclamation pressure. It recommends increasing \path|innodb_buffer_pool_size| to 32\,GiB and both \path|innodb_buffer_pool_instances| and \path|innodb_page_cleaners| from one to eight, expanding cache capacity and improving buffer management and flushing concurrency. Applying this configuration increases throughput by 95.0\% and reduces p95 latency by 80.2\%.

However, building a systematic tuning framework that diagnoses resource bottlenecks requires addressing two challenges.

\textbf{C1: How to systematically diagnose resource bottlenecks from runtime state?}
Systematic diagnosis needs an explicit scope of resources to inspect. An investigation driven only by available metrics can overlook resources outside their coverage and provide an incomplete view of the system~\cite{gregg2013thinking}.

Systematic diagnosis therefore requires first identifying the resources to inspect and then examining the relevant runtime state for each resource~\cite{gregg2013thinking}. We structure diagnosis around five common system-resource categories (CPU, I/O, network, memory, and disk) and two database-internal resource categories (locks and caches), drawing on the classification used in Alibaba Cloud PolarDB diagnostics~\cite{polardb_diagnosis}. These seven categories cover major resource limitations and contention mechanisms affecting database performance: CPU saturation delays query execution; I/O congestion prolongs reads and writes; network congestion slows data transfer; memory pressure can trigger paging; disk-space exhaustion can block writes; lock contention reduces concurrency; and ineffective caching increases storage reads~\cite{sqlserver_bottleneck_diagnosis,mysql_disk_full,mysql_buffer_pool}.

Within each resource category, diagnosis should jointly interpret relevant runtime state to determine whether and why the resource constrains performance, providing explicit evidence to guide knob adjustments~\cite{gregg2013thinking}. However, runtime state contains numerous interrelated variables, making it difficult to determine which variables are relevant to a diagnosis and how to interpret them together. For example, diagnosing row-lock contention requires distinguishing relevant lock variables from dozens of unrelated metrics and interpreting them jointly: a high count of lock-wait events alone may be benign if each wait is brief, whereas a few active waits can still indicate a severe bottleneck if accumulated waiting time is high~\cite{mysql_innodb_locking,mysql_status_variables}.

To address this difficulty, we introduce \textbf{structured bottleneck diagnosis} in DiagTune, assigning a specialized LLM agent to each of the seven resource categories. Each agent interprets relevant runtime state alongside current knob values and hardware profile to produce a structured evidence document in a unified format, connecting its bottleneck assessment and inferred causes with supporting runtime state, relevant knobs, and tuning directions.

\begin{figure*}[t]
    \centering
    \includegraphics[width=\textwidth]{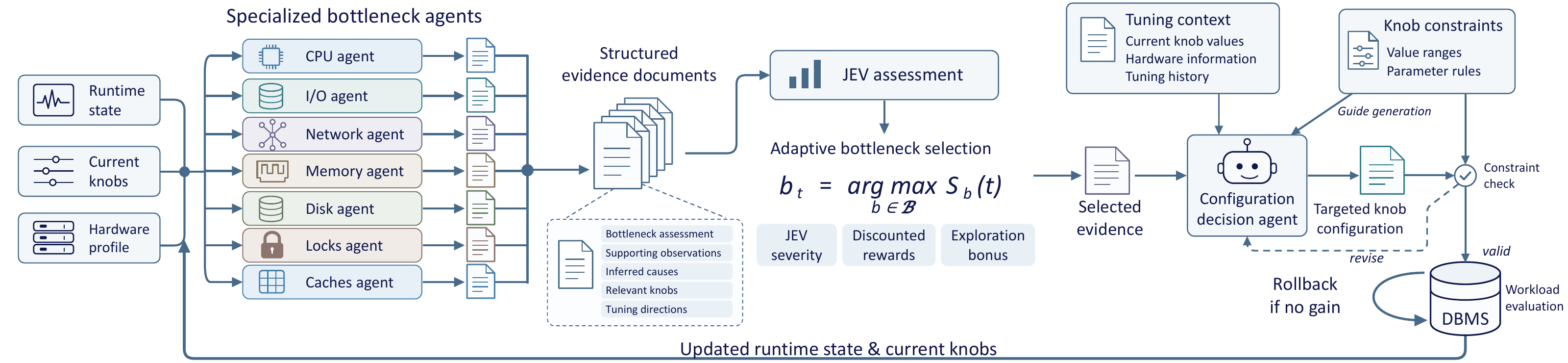}
    \captionsetup{skip=2pt}
    \caption{Overview of DiagTune.}
    \label{fig:overview}
    \par\vspace{-2mm}
\end{figure*}

\textbf{C2: How to effectively select a bottleneck for each tuning round?}

The structured evidence documents may reveal multiple potential resource bottlenecks and corresponding tuning directions. Applying adjustments across several directions simultaneously can obscure their individual effects. Practical tuning guidelines recommend addressing one bottleneck at a time and validating the resulting changes~\cite{adobe_performance_optimization,aerospike_backup_tuning}. We observe a similar pattern in our experiments. Considering all seven resource categories in each round yields a lower performance than targeting one category per round (Section~\ref{sec:ablation}). Choosing which bottleneck to address next raises two difficulties. First, the evidence documents explain bottlenecks in natural language but provide no common quantitative measure for comparing severity across resource categories. Second, current severity alone cannot establish the benefit of further knob adjustments. A severe bottleneck may stem from hardware limits or application and workload characteristics that cannot be resolved through database configuration alone~\cite{oracle_perf_overview}. For example, when queries lack appropriate indexes and repeatedly trigger full table scans, CPU continues to exhibit high severity, yet adjusting database knobs cannot eliminate the redundant computation without indexing or query rewriting~\cite{oracle_access_paths}. We also observe this in our ablation study, where I/O continued to receive a high severity score even after successive I/O adjustments failed to improve performance (Section~\ref{sec:ablation}). Relying solely on severity therefore risks repeatedly targeting bottlenecks that no longer respond to knob tuning. Effective selection should therefore balance severity estimates, recent tuning outcomes, and exploration of under-explored resources to decide whether to keep tuning a resource or switch to another.

To address these difficulties, we develop an \textbf{adaptive bottleneck selection} strategy. For the first difficulty, DiagTune applies JEV~\cite{jev_intro}, a specialized judgment model for calibrated probabilistic evaluation, to the seven evidence documents to obtain probability estimates of bottleneck severity that are comparable across resource categories. For the second, it scores each category with a formula inspired by discounted UCB~\cite{auer2002finite,garivier2011upper}, combining three terms: the current JEV estimate, which favors severe bottlenecks; discounted historical reward, which favors categories where recent adjustments produced improvements while letting older outcomes fade as shifting bottlenecks make tuning effectiveness non-stationary; and an exploration bonus that decreases with selection count, which keeps less frequently selected categories under consideration. Together, these terms keep DiagTune from repeatedly targeting a severe bottleneck with little remaining tuning potential.

To translate diagnostic findings into concrete configuration updates, we formulate an \textbf{evidence-guided recommendation} mechanism. Based on the category scores, DiagTune selects the highest-scoring bottleneck and passes its evidence document to an LLM-based configuration decision agent. The agent uses this evidence and the outcomes of earlier tuning rounds, together with the current configuration and available hardware, to recommend targeted knob adjustments. It also considers allowable knob ranges and dependencies among knobs when generating a valid configuration. Once the agent produces a recommendation, DiagTune validates the proposed configuration against these constraints before applying it to the DBMS and evaluating it under the workload. If the configuration improves on the best performance observed so far, DiagTune retains it. Otherwise, it restores the best-found configuration.

\textbf{Evaluation.} We evaluate DiagTune across OLTP and OLAP workloads, two DBMSs (MySQL and PostgreSQL), different hardware configurations, and database scales. Compared with the strongest baseline on each workload, DiagTune improves performance by 106.72\% and converges to its best-found configurations 2.3$\times$ faster on average. We further validate the effectiveness of its components through ablation studies and evaluate tuning performance and associated overhead across different LLMs.

\textbf{Contributions.} Our work makes the following contributions:

\par
\begingroup
\setlength{\parskip}{1.8pt}
\newcommand{\contribitem}{\par\noindent\hangindent=1.2em\hangafter=1\makebox[1.2em][l]{\textbullet}\ignorespaces}
\contribitem We propose DiagTune, an agentic configuration tuning framework built on a \emph{diagnose before you tune} principle. DiagTune decomposes bottleneck diagnosis into seven resource-specific subtasks, each handled by a dedicated LLM agent, and uses the resulting diagnoses to direct a decision agent toward targeted knob adjustments.
\contribitem We design \emph{structured bottleneck diagnosis} to construct resource-specific evidence documents, develop \emph{adaptive bottleneck selection} to dynamically choose a promising bottleneck to address, and formulate \emph{evidence-guided recommendation} to guide an LLM-based decision agent in deriving targeted knob adjustments from the selected evidence.
\contribitem We conduct extensive experiments across diverse workloads, DBMSs, hardware, and database scales, demonstrating DiagTune's effectiveness, tuning efficiency, and reliability.
\par
\endgroup

\section{DiagTune}
\label{sec:diagtune}

DiagTune is an agentic framework built on the diagnose-before-you-tune principle, reframing database configuration tuning as the iterative diagnosis and resolution of resource bottlenecks. As illustrated in Figure~\ref{fig:overview}, its tuning loop executes three stages in each round until the tuning budget is exhausted. First, in \emph{structured bottleneck diagnosis}, seven specialized LLM agents analyze the current runtime state, knob values, and hardware profile to produce resource-specific evidence documents (Section~\ref{sec:structured_diagnosis}). Second, in \emph{adaptive bottleneck selection}, JEV assesses these documents, and the resulting severity estimates are combined with discounted historical reward and an exploration bonus to select one target bottleneck $b_t$ (Section~\ref{sec:adaptive_selection}). Third, in \emph{evidence-guided recommendation}, a configuration decision agent draws on the selected evidence, tuning context, and knob constraints to propose targeted knob adjustments; DiagTune validates each proposal against parameter rules (revising it if any rule is violated) before deploying and evaluating it on the DBMS (Section~\ref{sec:configuration_recommendation}). Configurations that improve on the best observed performance are retained (otherwise rolled back), and the updated runtime state and knob values feed into the next round.

\subsection{Structured Bottleneck Diagnosis}
\label{sec:structured_diagnosis}

\begin{figure}[t]
    \centering
    \includegraphics[width=0.87\linewidth]{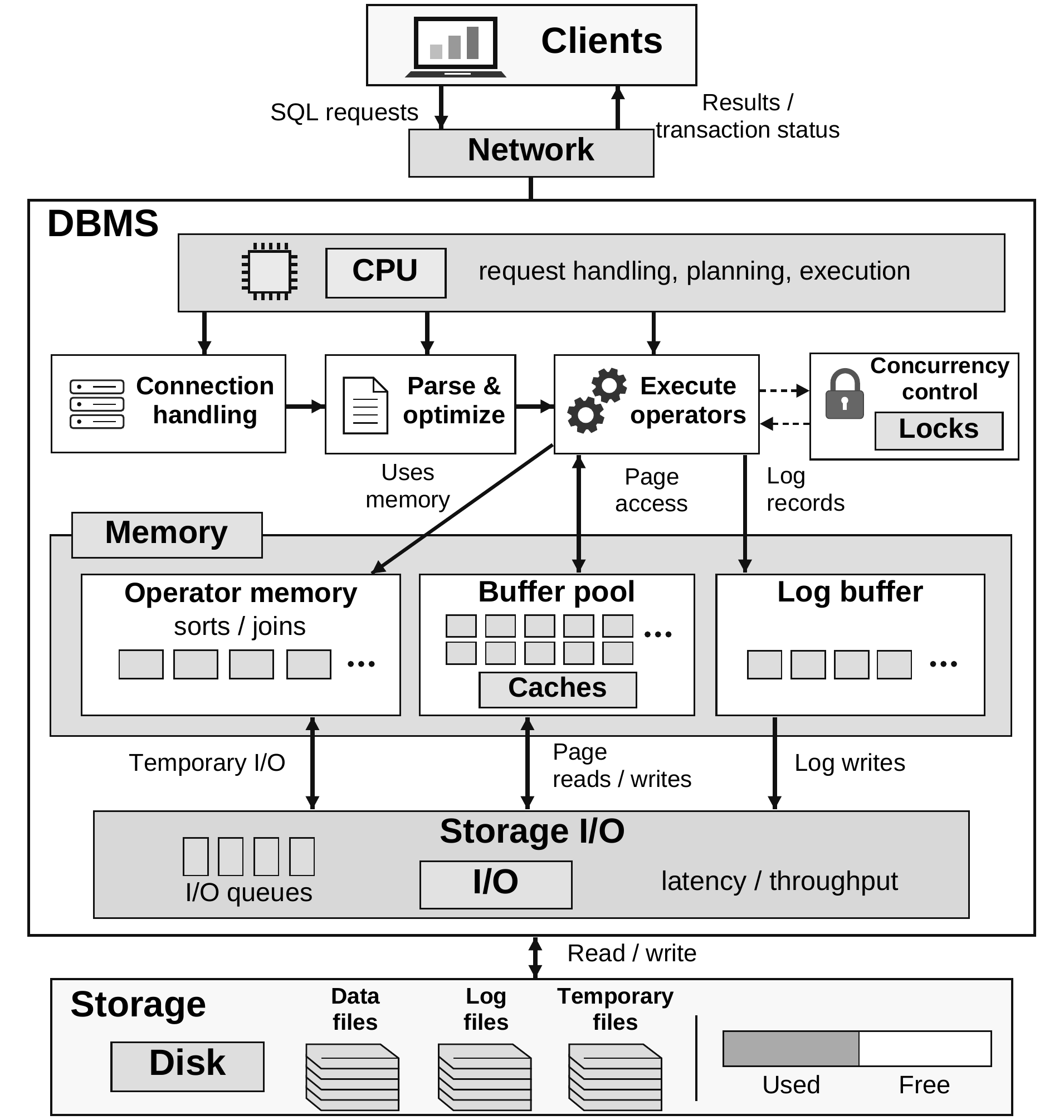}
    \captionsetup{skip=2pt}
    \caption{Resource dependencies in workload execution.}
    \label{fig:resource}
    \par\vspace{-3mm}
\end{figure}

We model the processing of database requests and their resource dependencies as shown in Figure~\ref{fig:resource}. Clients send SQL requests to the DBMS over the network. The DBMS handles connections, parses SQL statements, and generates optimized execution plans. These plans consist of execution operators, such as scans, joins, and updates, that carry out the requested data processing. CPU resources support connection handling, planning, and execution. During execution, operators use working memory for sorting and joining and access data pages through the buffer pool. Pages already cached in the buffer pool can be accessed directly; missing pages must be loaded from storage through the I/O subsystem. Modified pages are subsequently flushed back to data files, while updates generate log records that pass through the log buffer before being written to log files. Operations whose intermediate data exceed the available working memory can also generate temporary-file I/O. These operations share the storage I/O subsystem, while data, log, and temporary files occupy disk capacity. Throughout execution, concurrency control uses locks where required to coordinate access to shared data. Query results or transaction status are returned to clients over the network.

This execution model establishes seven resource categories for bottleneck inspection: five system-resource categories (CPU, I/O, network, memory, and disk)~\cite{gregg2013thinking,polardb_diagnosis} and two database-internal categories (locks and caches)~\cite{polardb_diagnosis}. Along the execution path, network, CPU, and locks correspond to client communication, query processing, and concurrency coordination~\cite{mysql_innodb_locking}, respectively. For storage, I/O captures read/write service capacity, whereas disk tracks space availability for data, logs, and temporary files. For in-memory data management, we separate memory and caches to address distinct diagnostic concerns, despite their physical overlap. Memory diagnosis examines overall memory availability, allocation across in-memory structures (such as buffer pools and execution buffers), and occupancy pressure~\cite{mysql_memory_use}. Cache diagnosis instead evaluates whether caching behavior, including page residency, replacement, and reclamation, sustains effective data reuse~\cite{mysql_buffer_pool,mysql_buffer_pool_flushing}.

\begin{figure}[t]
    \centering
    \includegraphics[width=0.73\linewidth]{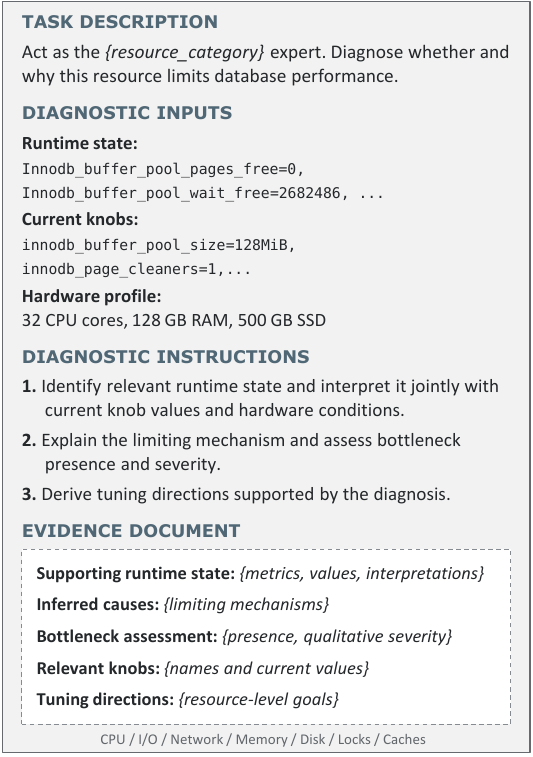}
    \captionsetup{skip=2pt}
    \caption{Prompt template for bottleneck diagnosis.}
    \label{fig:diagnosis_prompt}
    \par\vspace{-4mm}
\end{figure}

Based on these seven resource categories, we assign a specialized LLM agent to each category. Each agent focuses on the bottleneck mechanisms and diagnostic questions within its resource domain. Figure~\ref{fig:diagnosis_prompt} presents the prompt template for these resource experts. In each tuning round, all agents receive the same runtime state, current knob configuration, and hardware profile. Runtime state characterizes resource activity, pressure, and waiting, while current knob values describe the configuration under which these conditions arise. The hardware profile specifies the machine's CPU core count, memory capacity, and disk capacity, establishing available resource limits and constraining the feasible ranges of resource-dependent knobs.

Each expert organizes its diagnosis into a structured evidence document with five components: \emph{supporting runtime state}, \emph{inferred causes}, \emph{bottleneck assessment}, \emph{relevant knobs}, and \emph{tuning directions}. Supporting runtime state identifies the variables and values relevant to the assigned resource and explains their diagnostic significance. The expert interprets these findings jointly with the current settings of relevant knobs and hardware conditions to infer the underlying limiting mechanisms. Based on this analysis, the bottleneck assessment determines whether the resource currently constrains performance and qualitatively characterizes its severity. The expert then derives tuning directions from the inferred causes to alleviate the diagnosed resource bottleneck. This organization preserves the diagnostic reasoning from runtime state to bottleneck assessment and targeted tuning directions.

\subsection{Adaptive Bottleneck Selection}
\label{sec:adaptive_selection}

The structured evidence documents may reveal multiple potential bottlenecks and corresponding tuning directions. To determine which direction to pursue in the current round, DiagTune uses adaptive bottleneck selection to prioritize the resource category with the greatest estimated potential for further performance improvement.

To compare diagnostic findings across resource categories, DiagTune uses JEV~\cite{jev_intro}, a specialized judgment model designed for calibrated probabilistic evaluation over natural-language evidence. Given the seven structured evidence documents, JEV evaluates how strongly the supporting runtime state and inferred causes substantiate a bottleneck (distinguishing between confirmed bottlenecks, non-bottlenecks, and insufficient evidence) and outputs a calibrated bottleneck probability $J_b(t) \in [0, 1]$ for category $b$ in round $t$. Unlike general-purpose LLM-based scoring, this unified probabilistic assessment maps heterogeneous qualitative diagnoses onto a common, comparable scale with minimal overhead (under 0.5 seconds per round).

However, a high bottleneck probability does not necessarily imply substantial remaining tuning potential. We therefore incorporate two additional considerations into bottleneck selection: whether previous adjustments improved performance and the unexplored potential of less frequently selected categories. Previous gains suggest that a direction may warrant further tuning, whereas successive adjustments with little benefit motivate considering other bottlenecks. Meanwhile, categories that have never or rarely been selected may still offer substantial gains, and their limited history should not prevent them from being explored.

This trade-off resembles a multi-armed bandit problem, in which a decision-maker repeatedly selects an arm and observes its reward, while the rewards of unselected arms remain unknown~\cite{auer2002finite}. In our setting, each arm corresponds to a resource category, and the reward reflects the performance change resulting from targeted knob adjustments. Discounted UCB considers both the observed profitability of an arm and the uncertainty caused by limited feedback in an environment where rewards change over time~\cite{garivier2011upper}. It constructs a selection index by adding an exploration bonus to a discounted empirical mean reward and selects the arm with the highest index. The discounted mean emphasizes recent outcomes to track changing rewards, while the bonus favors arms with fewer effective observations, encouraging exploration. Drawing on this design, we combine discounted historical tuning rewards and an exploration bonus, and further weight them by the current bottleneck probability to guide selection using runtime evidence.

Inspired by discounted UCB~\cite{garivier2011upper}, we combine the current JEV bottleneck probability, historical performance gains, and an exploration bonus to score each resource category:

\begin{equation}
S_b(t)
=
\underbrace{J_b(t)}_{\text{(a)}}
\left[
1+
\underbrace{
\frac{
\sum_{s \in \mathcal{H}_b(t)} \gamma^{t-1-s} r_{b,s}
}{
\sum_{s \in \mathcal{H}_b(t)} \gamma^{t-1-s}
}
}_{\text{(b)}}
+
\underbrace{
\sqrt{\frac{2\ln t}{n_b(t)+1}}
}_{\text{(c)}}
\right].
\label{eq:bottleneck_score}
\end{equation}

We explain the score through the three components marked in Equation~\ref{eq:bottleneck_score}. Here, $S_b(t)$ is the selection score of resource category $b$ in tuning round $t$, and $J_b(t)$ is its current JEV bottleneck probability. The set $\mathcal{H}_b(t)$ contains all rounds before $t$ in which resource category $b$ was selected. For each round $s \in \mathcal{H}_b(t)$, $r_{b,s}$ denotes the corresponding tuning reward. The discount factor $\gamma \in (0,1]$ controls the relative weight of earlier rewards, and $n_b(t)$ is the number of times category $b$ has been selected before round $t$.

\noindent\textbf{(a) Current bottleneck probability.} The factor $J_b(t)$ represents the probability that resource category $b$ currently constitutes a performance bottleneck. It multiplies the entire bracket, weighting both historical feedback and exploration by the current diagnostic evidence. For otherwise equal terms, a higher bottleneck probability produces a higher selection score. When the evidence for a bottleneck weakens, this weighting reduces the influence of its previous gains and exploration bonus.

\noindent\textbf{(b) Discounted historical reward.} The middle term summarizes the effectiveness of previous adjustments targeting category $b$. For each evaluated round $s$ targeting this category, we define
\begin{equation}
r_{b,s} =
\begin{cases}
1, & \text{if } f_s \text{ improves over } f_{\mathrm{best},s-1}, \\
0, & \text{otherwise},
\end{cases}
\label{eq:tuning_reward}
\end{equation}
where $f_s$ is the evaluated performance and $f_{\mathrm{best},s-1}$ is the best performance observed before round $s$, taking the maximum for higher-is-better metrics and the minimum for lower-is-better metrics. Thus, $r_{b,s}=1$ indicates a performance improvement ($f_s > f_{\mathrm{best},s-1}$ for higher-is-better metrics, or $f_s < f_{\mathrm{best},s-1}$ for lower-is-better metrics) and $r_{b,s}=0$ indicates no improvement. The numerator in component~(b) accumulates these rewards with weights $\gamma^{t-1-s}$, and the denominator normalizes the sum by the total weight to obtain a weighted average in $[0,1]$. Therefore, the term reflects the discounted improvement rate of evaluated adjustments targeting category $b$: repeated improvements sustain a category's priority, whereas subsequent non-improving rounds lower its average and encourage a change in tuning direction. For $\gamma \in (0,1)$, recent outcomes receive greater weight than earlier ones, allowing the estimate to respond to changes in tuning potential. Smaller values of $\gamma$ emphasize recent outcomes more strongly, whereas $\gamma=1$ assigns equal weight to all past outcomes.

\noindent\textbf{(c) Exploration bonus.} The rightmost term encourages exploration of categories whose tuning potential remains uncertain. Together with the weighting by $J_b(t)$, it gives categories with high bottleneck probabilities but limited tuning history greater opportunities to be selected, helping DiagTune avoid repeatedly focusing on the highest-probability category or directions with previously observed gains. The bonus combines the current round $t$ and the cumulative selection count $n_b(t)$. Its logarithmic numerator increases slowly with the number of rounds, gradually raising the bonus for categories whose selection counts remain unchanged. Its denominator gives less frequently selected categories larger bonuses and reduces this advantage as they receive more selections. The square root moderates the dependence on both quantities, and the $+1$ in the denominator $n_b(t)+1$ prevents division by zero when category $b$ has never been selected.

The constant $1$ preserves a direct contribution from the current bottleneck probability. In the first round, the historical reward term is zero because $\mathcal{H}_b(1)$ is empty, and the exploration bonus is zero because $\ln 1=0$. Thus, $S_b(1)=J_b(1)$, and DiagTune initially selects the category with the highest JEV bottleneck probability.

Together, these components prioritize resources supported by current diagnostic evidence while balancing productive historical reward with opportunities for exploration. Based on the resulting scores, DiagTune selects the resource category with the highest score:
\begin{equation}
b_t
=
\operatorname*{arg\,max}_{b \in \mathcal{B}} S_b(t),
\label{eq:bottleneck_selection}
\end{equation}
where $\mathcal{B}$ denotes the seven resource categories. The structured evidence document for $b_t$ then guides the configuration decision agent's recommendation.

\subsection{Evidence-Guided Recommendation}
\label{sec:configuration_recommendation}

\begin{figure}[t]
    \centering
    \includegraphics[width=0.78\linewidth]{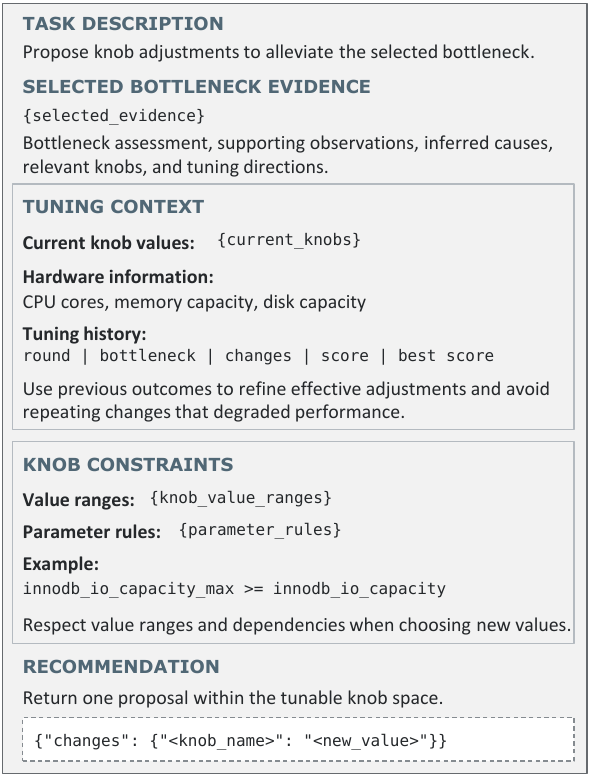}
    \captionsetup{skip=2pt}
    \caption{Prompt template for the decision agent.}
    \label{fig:recommendation_prompt}
    \par\vspace{-3mm}
\end{figure}

Following adaptive bottleneck selection, DiagTune uses the diagnosis of the selected bottleneck to dynamically generate targeted knob adjustments, validates the proposed configuration, and evaluates its performance under the workload, as shown in Figure~\ref{fig:overview}. Rather than confining search to a statically preselected knob subset, an LLM-based configuration decision agent draws on the full tunable knob space using the structured evidence document for the selected resource category $b_t$, the tuning context, and the knob constraints. Figure~\ref{fig:recommendation_prompt} presents the prompt template for the decision agent.

The selected evidence document links the observed runtime state to the inferred causes of the bottleneck and identifies possible tuning directions. The tuning context includes the current knob values, hardware profile, and tuning history. The current knob values establish the starting point for each adjustment, while the hardware profile describes the available CPU, memory, and disk resources. For each evaluated round, the tuning history records the selected resource category, the knob changes, the measured performance, and the best performance observed so far. These records help the agent refine adjustments that improved performance and avoid repeating those that performed poorly.

DiagTune constructs knob constraints to guard against unsafe configurations arising from LLM hallucinations~\cite{huang2025survey} and to specify how related knobs can be configured together. An LLM may recommend a value that the DBMS does not support~\cite{agenttune}. Even when individual values are valid, their combination may violate a dependency, causing the DBMS to reject the configuration or apply a different value from the one requested~\cite{chen2020understanding}. Before tuning, we prepare a parameter-constraint document based on the MySQL reference manual that records allowable value ranges, prohibited settings, and dependencies among knobs. For example, the minimum value of \texttt{innodb\_log\_write\_ahead\_size} is 512 bytes and its maximum is the configured \texttt{innodb\_page\_size}~\cite{mysql_innodb_parameters}. MySQL also requires \texttt{innodb\_io\_capacity\_max} to be at least as large as \texttt{innodb\_io\_capacity}~\cite{mysql_io_capacity}.

Before the decision agent generates a recommendation, DiagTune supplies it with this document alongside the selected evidence and tuning context. The agent uses these inputs to choose which knobs to modify and returns a structured \texttt{changes} mapping from knob names to proposed values. DiagTune then checks the resulting configuration against the same constraints, including dependencies between modified knobs and those that retain their current values. If a constraint is violated, DiagTune returns the affected knobs and the violated rule to the agent for revision. It validates each revised recommendation and deploys the configuration only after all specified constraints are satisfied.

DiagTune applies dynamic knob changes at runtime and restarts the DBMS only when required by a modified knob. It then evaluates the candidate under the workload and records the attempted changes and measured performance in the tuning history. A candidate that improves on the best performance becomes the new best-found configuration. Otherwise, DiagTune restores the previous best configuration before the next round.

\section{Experimental Evaluation}
\label{sec:evaluation}

\subsection{Experimental Setup}
\label{sec:experimental_setup}

\noindent\textbf{Hardware and Software.}
Unless otherwise specified, we conduct all experiments on a Linux server (Ubuntu~24.04, kernel~6.8) equipped with 32~vCPUs (AMD EPYC 7713), 128~GB of RAM, and a 500~GB SSD-backed virtual disk, running MySQL~8.0.46 by default.

\noindent\textbf{Workloads.}
We evaluate DiagTune on four OLTP workloads (TPC-C~\cite{tpcc}, YCSB~\cite{ycsb}, Smallbank~\cite{cahill2009serializable}, and Sysbench~\cite{sysbench}) and two OLAP workloads (TPC-H~\cite{tpch} and JOB~\cite{leis2015good}). For TPC-C, we use 16 warehouses ($\approx$1.6~GB) and 16 concurrent terminals. For YCSB, we use Workload A with 500,000 records (10 fields of 1,000 bytes each, $\approx$5~GB) and 64 concurrent clients, issuing equal proportions of reads and updates under a uniform access distribution. For Smallbank, we use 32 million accounts ($\approx$8.7~GB) and 32 concurrent clients. For Sysbench, we run the read-write workload with 32 threads on 32 tables of 1,600,000 rows each ($\approx$10~GB). For TPC-H, we execute all 22 queries at scale factor 1 ($\approx$1~GB), and for JOB, we execute all 113 queries on the IMDb dataset ($\approx$3.3~GB).

\noindent\textbf{Baselines.}
We compare DiagTune with several state-of-the-art database tuning methods: (1) GPTuner~\cite{gptuner}, which combines LLM-guided search-space optimization with coarse-to-fine Bayesian optimization; (2) DB-BERT~\cite{dbbert}, which extracts tuning hints using BERT to guide reinforcement learning; (3) AgentTune~\cite{agenttune}, which combines LLM agents with tree-based configuration search; and (4) CDBTune~\cite{cdbtune}, which uses deep reinforcement learning for configuration tuning. We also include two rule-based tuners: MySQLTuner~\cite{mysqltuner} for MySQL and PGTune~\cite{pgtune} for PostgreSQL. We use the default configuration of each DBMS as a reference baseline.

\noindent\textbf{Tuning Settings.}
In the MySQL experiments, we run all methods with the default MySQL configuration as the starting point. Each tuning session has a wall-clock budget of 100 minutes, including time spent on LLM inference where applicable, applying configurations, restarting the DBMS when required, and executing workloads. Each OLTP evaluation uses a 120-second measurement window, while each OLAP evaluation runs the complete query set. We use DeepSeek-V4.1-Flash~\cite{deepseek_flash} as the default backend for all methods that use a generative LLM and follow the method-specific settings reported in the baselines' original papers or provided in their released implementations. We run three tuning sessions for each method on each workload and report the median best-so-far performance over time. In the main experiment (Figure~\ref{fig:mysql_performance}), the shaded bands show the interquartile range across the three sessions at each time point. For DiagTune, we set the discount factor for adaptive bottleneck selection to $\gamma=0.8$.

\noindent\textbf{Evaluation Metrics.}
For OLTP workloads, optimizing throughput alone can degrade tail latency under high concurrency. Following prior work that jointly accounts for throughput and tail latency~\cite{cdbtune,restune}, we use $\mathrm{TPS}/\mathrm{p95}$ as the unified optimization objective, where $\mathrm{TPS}$ is throughput in transactions per second and $\mathrm{p95}$ is the 95th-percentile latency. Higher values indicate better performance (both higher throughput and lower tail latency). For OLAP workloads, we use total query execution latency as the optimization objective, with lower values indicating better performance.

\subsection{Implementation Details}
\label{sec:implementation}

We describe the preparation of the tunable knob space and runtime state using MySQL 8.0.46 as an example. These steps are adapted to the configuration variables and runtime-state interfaces of each DBMS.

\subsubsection{Tunable Knob Space}
We construct the tunable knob space by removing 446 of the 632 global system variables retrieved through \texttt{SHOW GLOBAL VARIABLES}, retaining 186 performance-related knobs. Specifically, to preserve strict ACID guarantees~\cite{mysql_acid}, we exclude knobs that weaken commit durability (e.g., \path|innodb_flush_log_at_trx_commit|, \path|sync_binlog|, and \path|innodb_doublewrite|), transaction isolation (e.g., \path|transaction_isolation|), or integrity-constraint enforcement (e.g., \path|foreign_key_checks|)~\cite{mysql_innodb_parameters,mysql_replication_options,mysql_system_variables}. We also exclude administrative settings (replication, server identity, security, storage layout, and recovery)~\cite{mysql_replication_options,mysql_system_variables,mysql_innodb_parameters}, logging and monitoring controls~\cite{mysql_logging,mysql_performance_schema}, and read-only metadata~\cite{mysql_system_variables}.

To ensure a fair comparison, DiagTune and all baselines in the MySQL experiments operate within this same eligible knob pool. For baselines with predefined knob sets, we remove any knobs outside this pool before tuning; each baseline otherwise follows its original tuning procedure.

\subsubsection{Knob Value Ranges}
We define the allowable ranges of numerical knobs using the minimum and maximum values in the MySQL reference manual~\cite{mysql_system_variables}. For resource-dependent knobs, such as \path|innodb_buffer_pool_size| and \path|innodb_buffer_pool_instances|, we further restrict these ranges according to the server's hardware resources. These ranges form part of the knob constraints used to guide configuration generation and validate recommended values.

\subsubsection{Runtime State Collection and Preprocessing}
To observe all seven resource categories, we collect 133 runtime metrics: 74 InnoDB metrics from \texttt{INNODB\_METRICS}~\cite{mysql_innodb_metrics}, 38 MySQL status variables from \texttt{SHOW GLOBAL STATUS}~\cite{mysql_status_variables}, and 21 host-level operating system metrics.

Over each workload measurement window, we summarize cumulative counters ($i \in \mathcal{C}$) as per-second rates from readings taken immediately before and after execution, and periodically sampled OS metrics ($i \in \mathcal{G}$) as window averages:
\begin{equation}
x_i^{(t)} =
\begin{cases}
\dfrac{m_{i,\mathrm{after}}^{(t)} - m_{i,\mathrm{before}}^{(t)}}{T_t},
& i \in \mathcal{C}, \\[8pt]
\dfrac{1}{K_t}\displaystyle\sum_{k=1}^{K_t} m_{i,k}^{(t)},
& i \in \mathcal{G},
\end{cases}
\label{eq:runtime_state_preprocessing}
\end{equation}
where $x_i^{(t)}$ is the processed value of metric $i$ in round $t$, $m_{i,\mathrm{before}}^{(t)}$ and $m_{i,\mathrm{after}}^{(t)}$ are the pre- and post-execution counter readings over $T_t$ seconds, and $m_{i,k}^{(t)}$ is the $k$-th of $K_t$ periodic samples.

\begin{figure*}[t]
    \centering

    \includegraphics[width=0.6\textwidth]
    {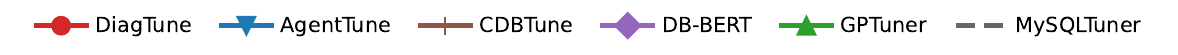}
    \par\vspace{-1mm}

    \includegraphics[width=0.25\textwidth]
    {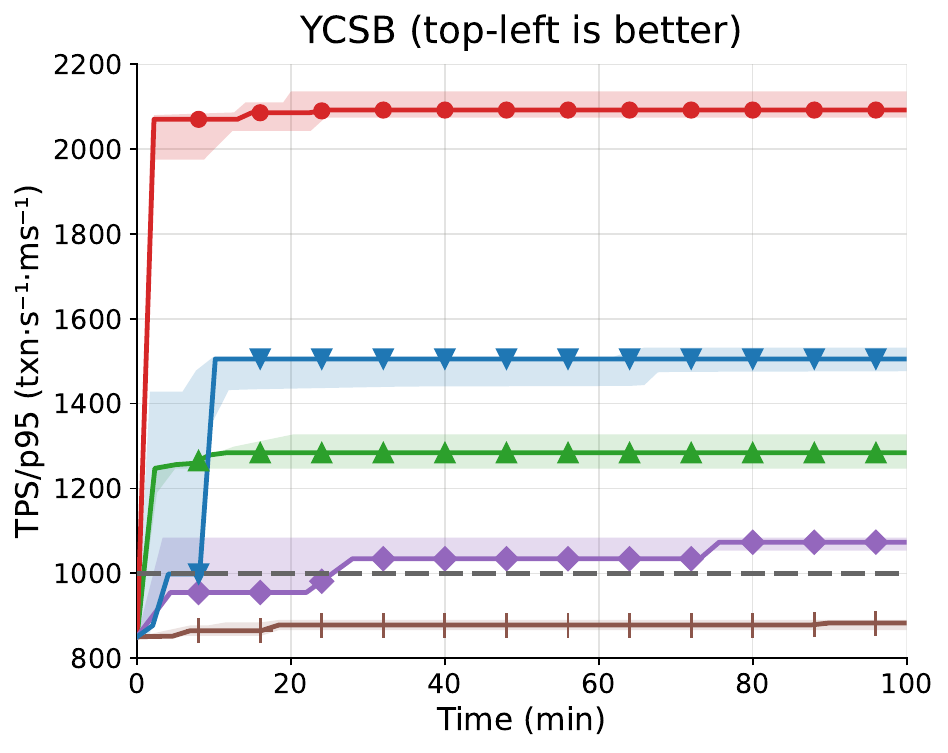}%
    \hspace{2mm}%
    \includegraphics[width=0.25\textwidth]
    {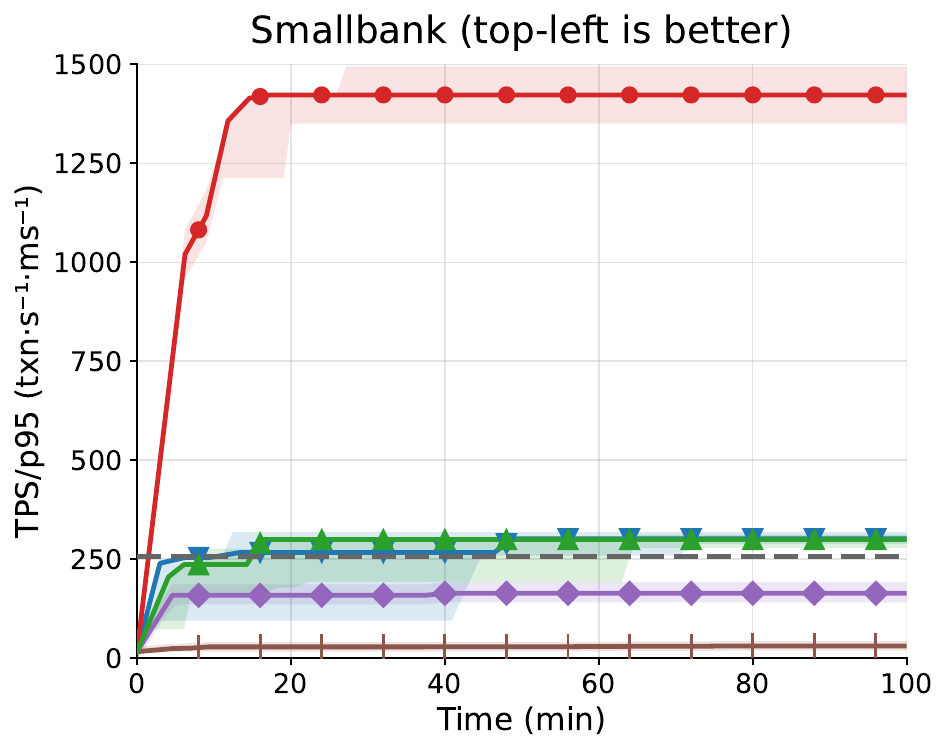}%
    \hspace{2mm}%
    \includegraphics[width=0.25\textwidth]
    {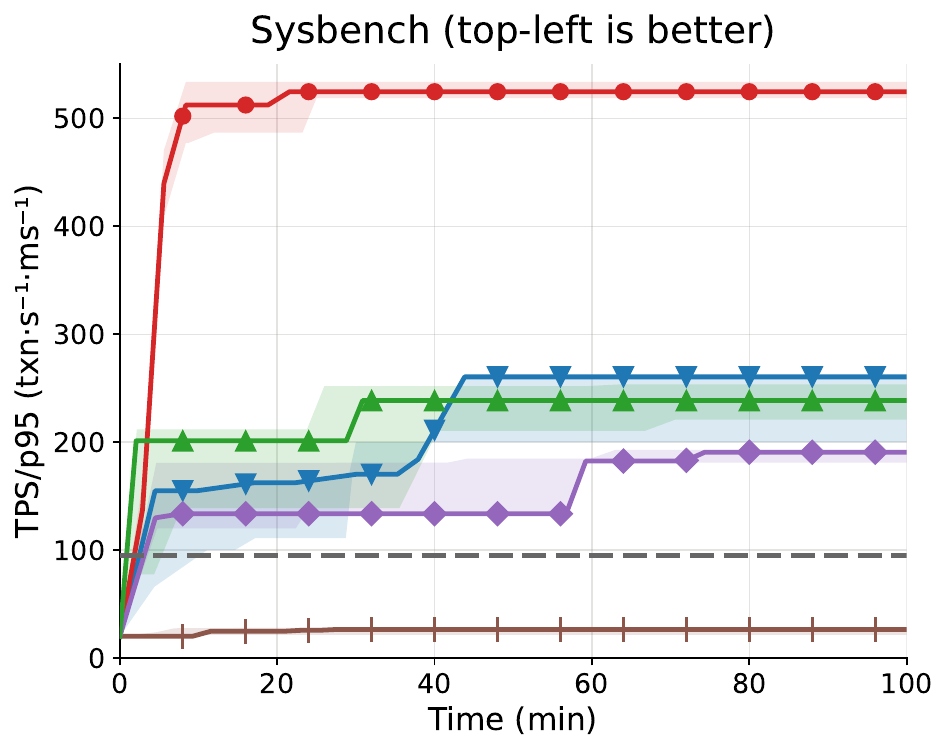}

    \par\vspace{0mm}

    \includegraphics[width=0.25\textwidth]
    {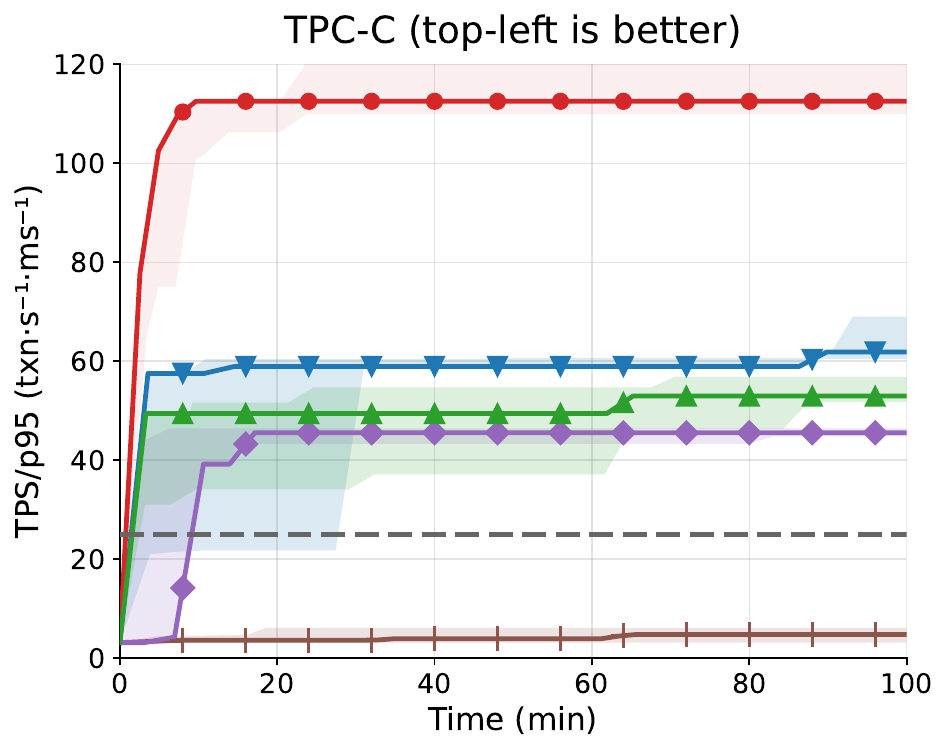}%
    \hspace{2mm}%
    \includegraphics[width=0.25\textwidth]
    {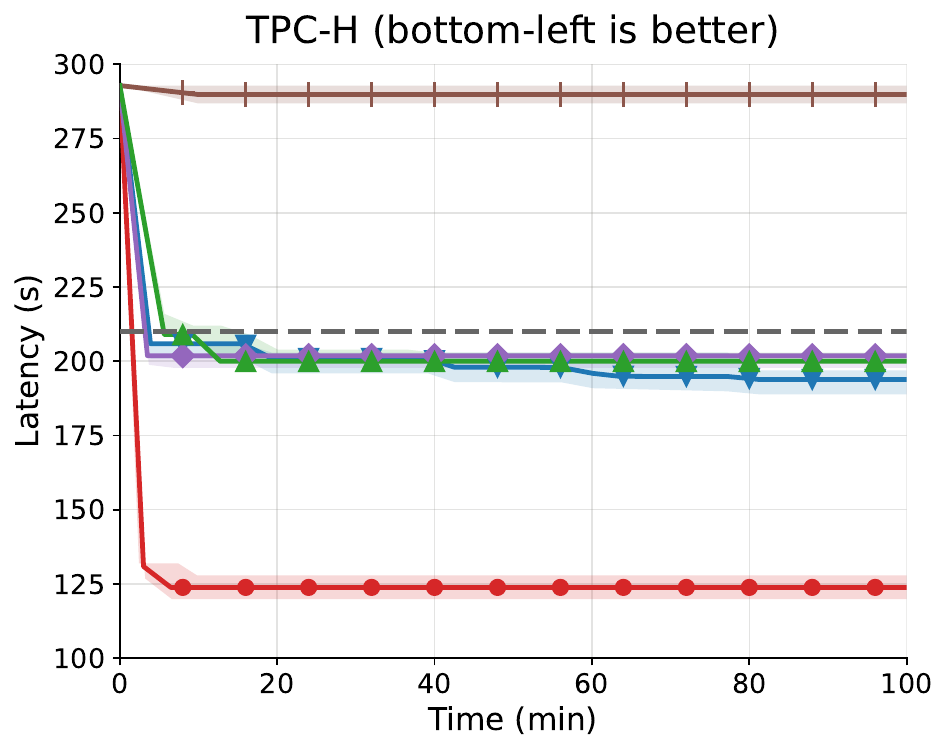}%
    \hspace{2mm}%
    \includegraphics[width=0.25\textwidth]
    {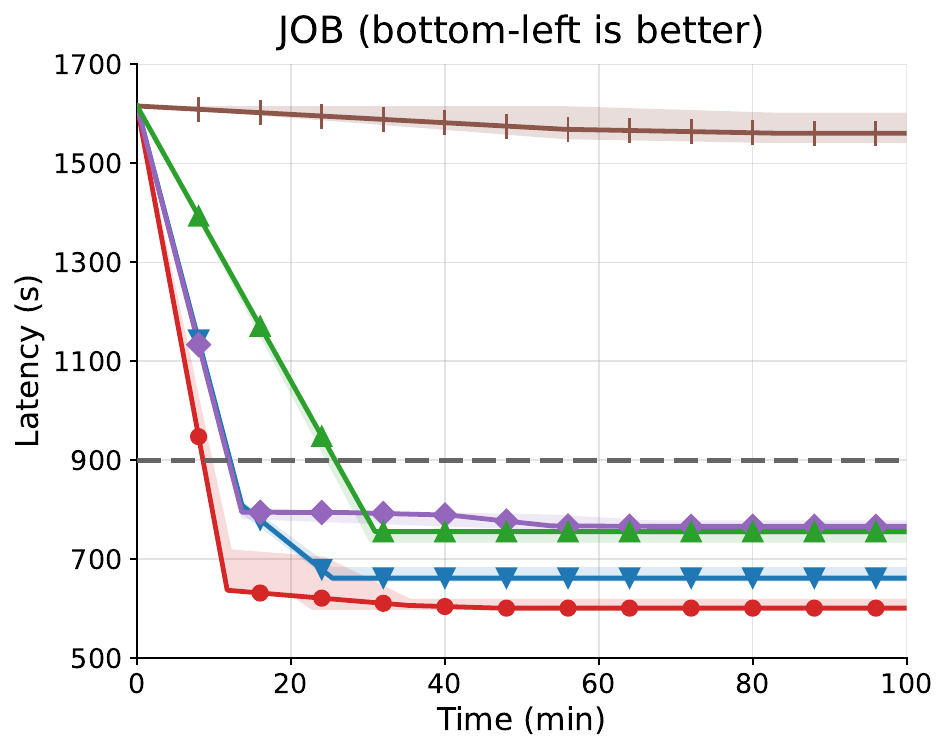}
    \captionsetup{skip=2pt}
    \caption{Best-found performance over tuning time on six MySQL workloads.}
    \label{fig:mysql_performance}
    \par\vspace{-1mm}
\end{figure*}

\subsection{Main Results}
\label{sec:main_results}

\noindent\textbf{DiagTune discovers superior configurations.}
As shown in Figure~\ref{fig:mysql_performance}, DiagTune outperforms all baselines across the six workloads, achieving an average relative performance improvement of 106.72\% over the strongest baseline for each workload. For example, it improves $\mathrm{TPS}/\mathrm{p95}$ over AgentTune by 101.39\% on Sysbench and 372.28\% on Smallbank. MySQLTuner provides only a single configuration recommendation without iterative refinement, while CDBTune must learn a policy from scratch and therefore struggles to achieve effective performance improvements within a limited tuning time. DB-BERT, GPTuner, and AgentTune rely on iterative search over a statically narrowed knob space without bottleneck diagnosis, which restricts their exploration of higher-performing configurations. In contrast, DiagTune uses structured bottleneck diagnosis to identify active bottlenecks, pivots as bottlenecks change, and dynamically derives targeted adjustments from the full tunable knob space to achieve higher final performance.

\noindent\textbf{DiagTune improves tuning efficiency.}
Across the six workloads, DiagTune converges to its best-found configurations on average 2.3$\times$ faster than the strongest baselines. Existing iterative baselines rely on repeated trial-and-error exploration guided by performance feedback, often spending substantial time evaluating candidates with limited impact. DiagTune, however, employs adaptive bottleneck selection to determine which bottleneck to address in each round. Specifically, it favors severe bottlenecks, avoids lingering on those that yield no further improvement, and explores less-tried resources with remaining potential. By focusing each round on promising directions, DiagTune reduces wasted iterations and accelerates convergence.

\noindent\textbf{DiagTune recommends valid configurations.}
Following AgentTune~\cite{agenttune}, we classify a recommended configuration as invalid if it violates a knob range or dependency, causes the DBMS to fail to start or crash during workload execution, or degrades performance by at least 10\% relative to the default configuration. Pooling all recommended configurations across tuning rounds and all six workloads (Table~\ref{tab:invalid_config_rate}), DiagTune, AgentTune, and MySQLTuner all achieve a 0\% invalid configuration rate. While AgentTune relies on range pruning and rule-based safety checks during tree search~\cite{agenttune} and MySQLTuner restricts itself to predefined knobs and rules, DiagTune ensures validity through the tuning history and knob-constraint validation in Section~\ref{sec:configuration_recommendation}. Removing these mechanisms one at a time confirms their contribution: the invalid rate rises from 0\% to 4.76\% without knob constraints and to 1.81\% without tuning history.

\begin{table}[t]
    \centering
    \captionsetup{skip=2pt}
    \caption{Invalid configuration rates across six workloads.}
    \label{tab:invalid_config_rate}
    \small
    \begin{tabular}{@{}lr@{}}
        \toprule
        Method & Invalid configuration rate \\
        \midrule
        AgentTune  & 0\% \\
        CDBTune    & 55.5\% \\
        DB-BERT    & 13.0\% \\
        GPTuner    & 11.2\% \\
        MySQLTuner & 0\% \\
        \midrule
        DiagTune                   & 0\% \\
        \quad w/o knob constraints & 4.76\% \\
        \quad w/o tuning history   & 1.81\% \\
        \bottomrule
    \end{tabular}
    \par\vspace{-1mm}
\end{table}

\begin{figure*}[t]
    \centering
    \begin{minipage}{0.74\textwidth}
        \centering
        \includegraphics[width=0.60\linewidth]{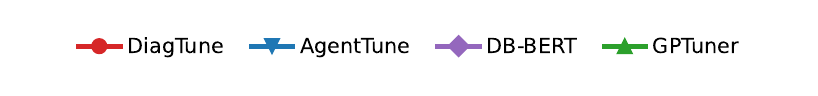}
        \par\vspace{-2mm}
        \noindent
        \includegraphics[width=0.33\linewidth]{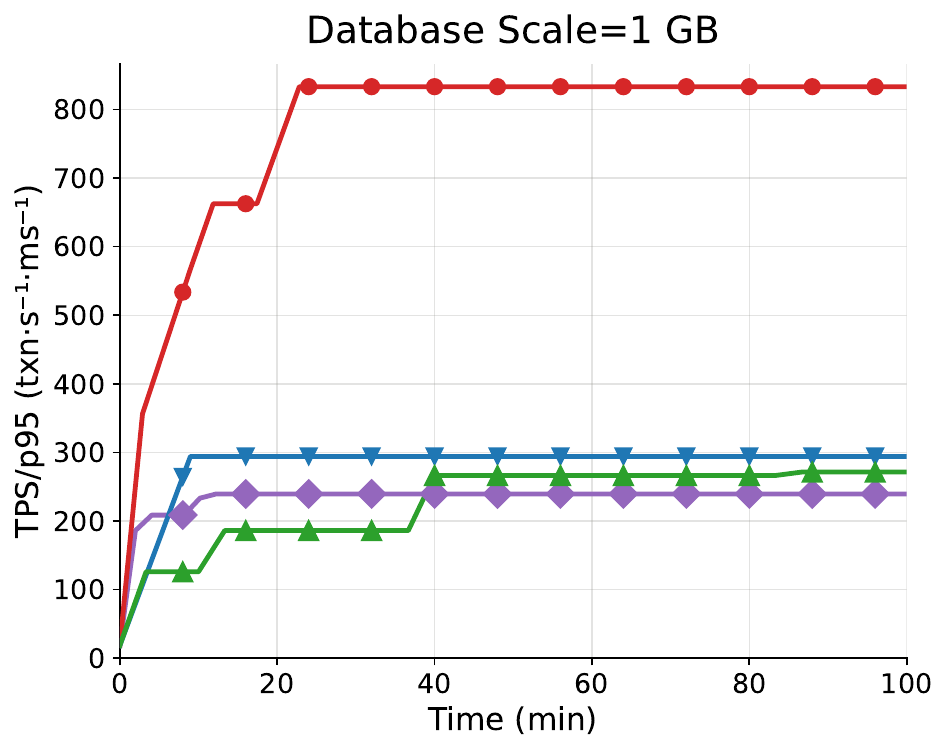}%
        \hfill
        \includegraphics[width=0.33\linewidth]{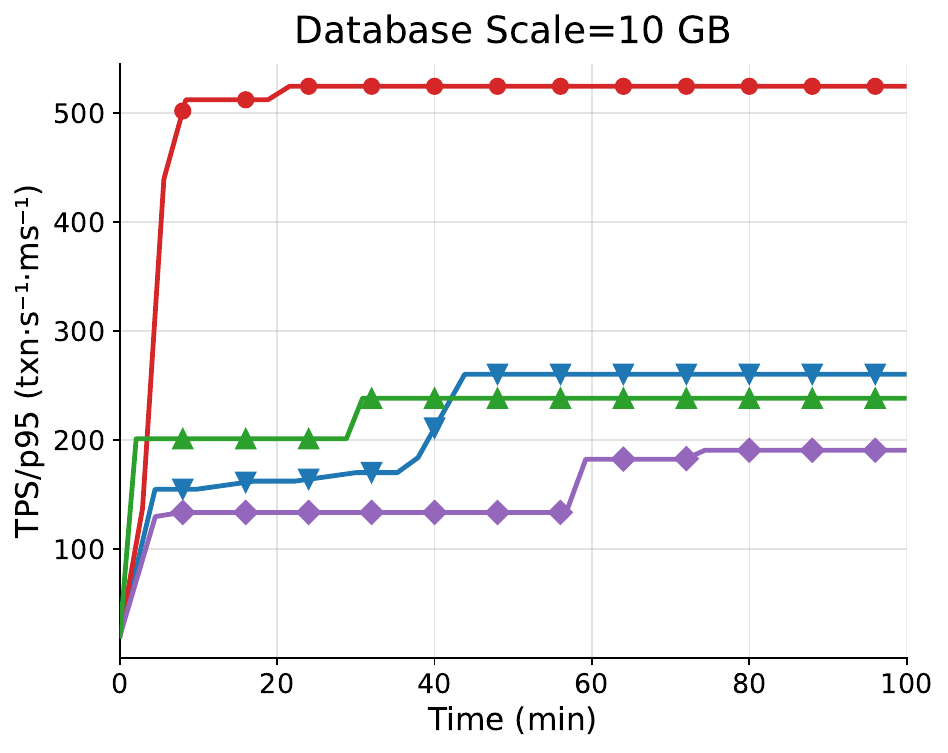}%
        \hfill
        \includegraphics[width=0.33\linewidth]{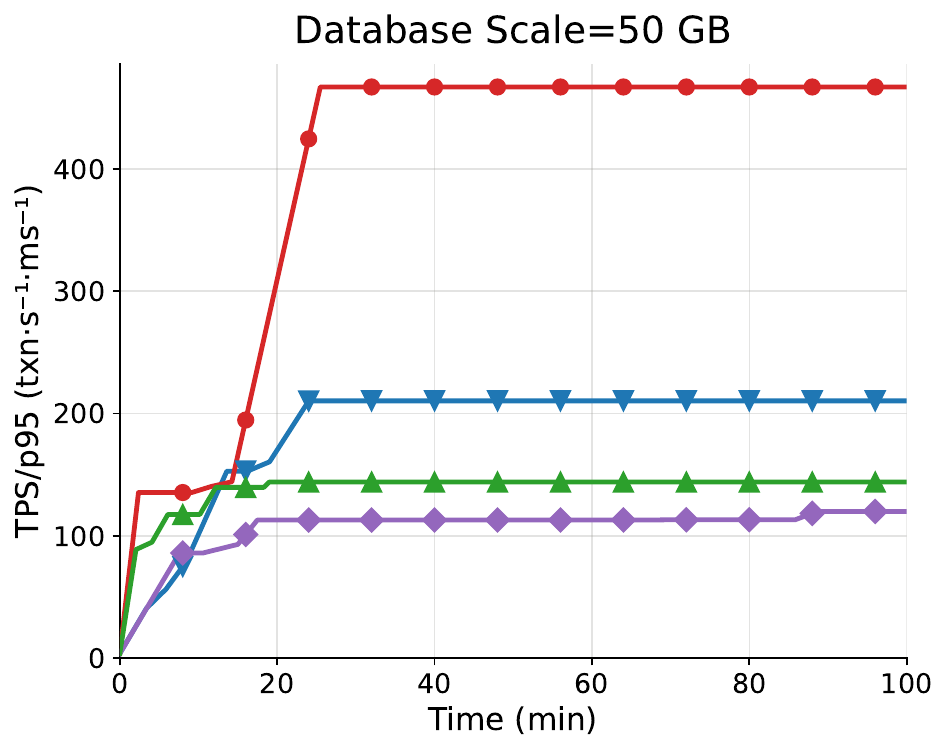}
        \captionsetup{skip=2pt}
        \caption{Best-found performance over tuning time at different database scales.}
        \label{fig:database_scaling}
    \end{minipage}
    \par\vspace{-2mm}
\end{figure*}

\begin{figure*}[t]
    \centering
    \setlength{\comparisonplotheight}{0.19\textwidth}
    \setlength{\comparisonlegendheight}{0.035\textwidth}

    \begin{minipage}[t]{0.75\textwidth}
        \vspace{0pt}
        \centering

        \begin{minipage}[c][\comparisonlegendheight][c]{\linewidth}
            \centering
            \includegraphics[
                width=0.85\linewidth,
                trim=0 17bp 0 15bp,
                clip
            ]{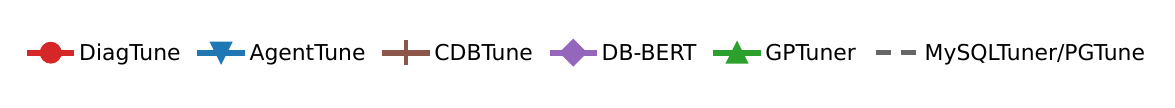}
        \end{minipage}
        \par\vspace{-1mm}

        \begin{minipage}[t]{0.32\linewidth}
            \centering
            \makebox[\linewidth][c]{%
                \includegraphics[height=\comparisonplotheight]
                    {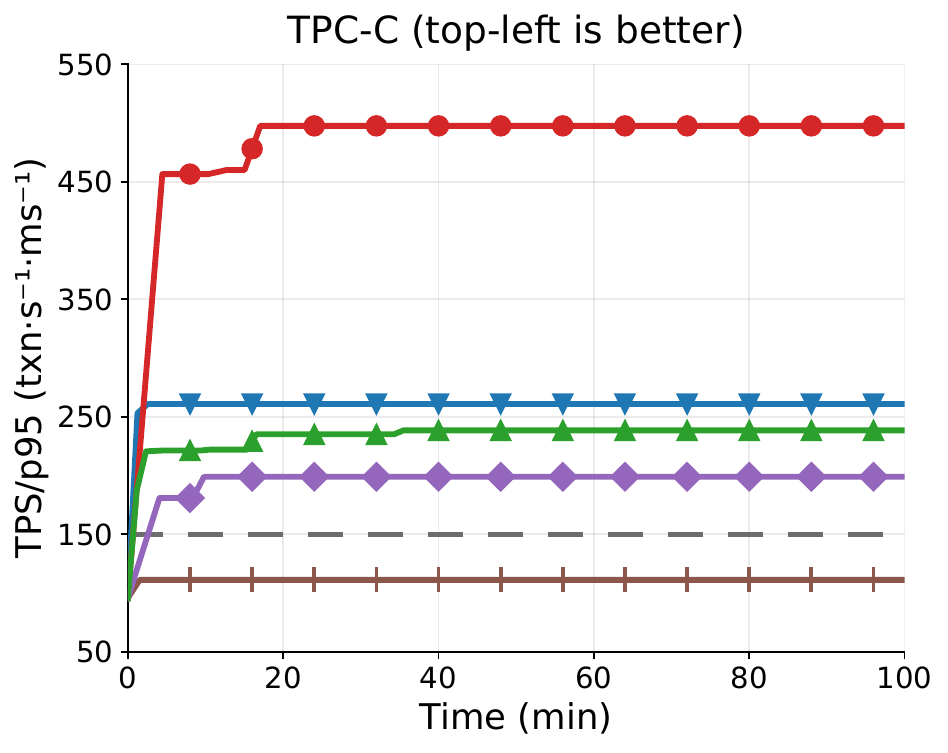}%
            }
            \par{\small (a)}
        \end{minipage}%
        \hspace{0mm}%
        \begin{minipage}[t]{0.32\linewidth}
            \centering
            \makebox[\linewidth][c]{%
                \includegraphics[height=\comparisonplotheight]
                    {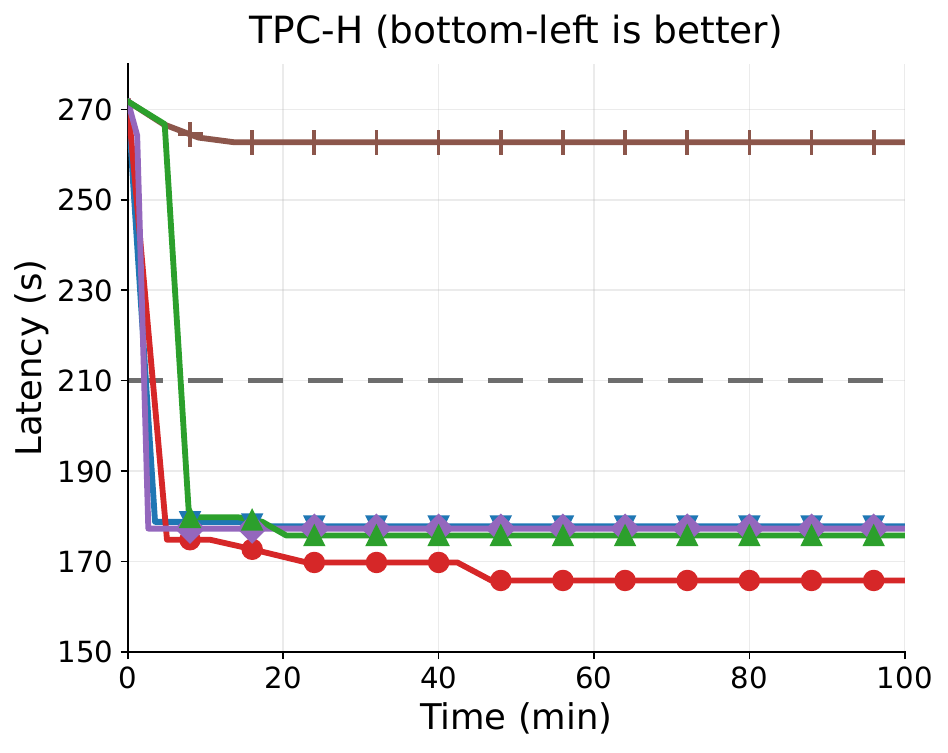}%
            }
            \par{\small (b)}
        \end{minipage}%
        \hspace{0mm}%
        \begin{minipage}[t]{0.32\linewidth}
            \centering
            \makebox[\linewidth][c]{%
                \includegraphics[height=\comparisonplotheight]
                    {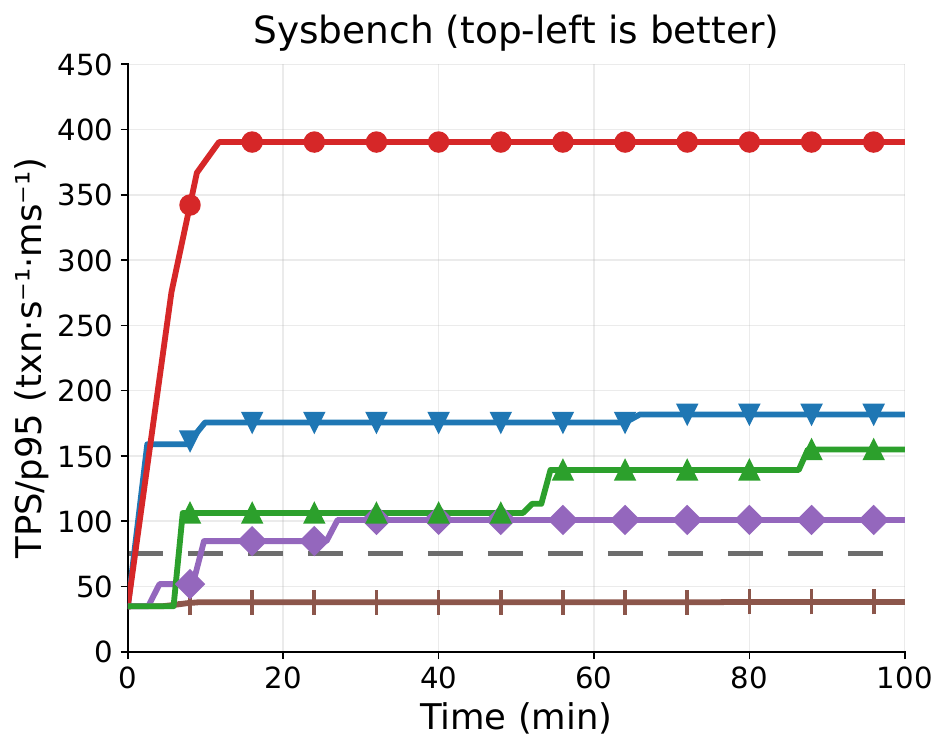}%
            }
            \par{\small (c)}
        \end{minipage}

        \captionsetup{skip=2pt}
        \caption{Generalization across database engines and hardware
        configurations: (a) PostgreSQL with TPC-C,
        (b) PostgreSQL with TPC-H, and
        (c) MySQL with Sysbench on a lower-spec server.}
        \label{fig:hardware_dbms_generalization}
    \end{minipage}%
    \hspace{0.02\textwidth}%
    \begin{minipage}[t]{0.23\textwidth}
        \vspace{0pt}
        \centering

        \begin{minipage}[c][\comparisonlegendheight][c]{\linewidth}
            \centering
            \includegraphics[width=\linewidth]
                {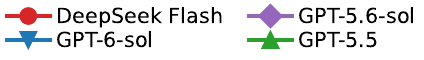}
        \end{minipage}
        \par\vspace{-1mm}

        \makebox[\linewidth][c]{%
            \includegraphics[height=\comparisonplotheight]
                {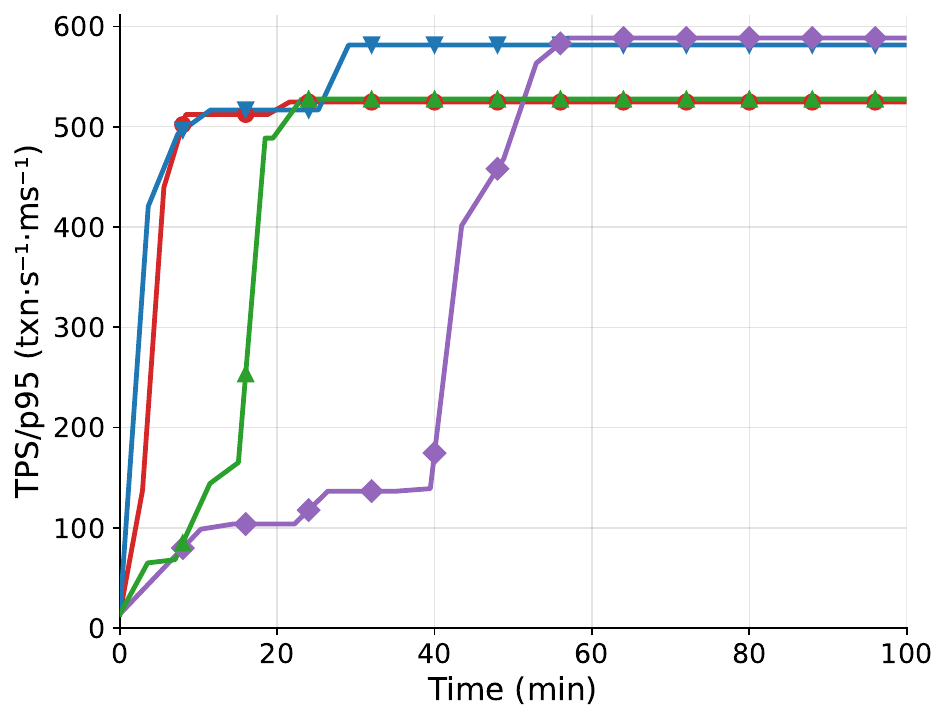}%
        }
        \par{\small\phantom{(a)}}

        \captionsetup{skip=2pt}
        \caption{Effect of different LLMs.}
        \label{fig:llm_comparison}
    \end{minipage}
    \par\vspace{-2mm}
\end{figure*}

\subsection{Scalability Study}
\label{sec:scalability}

In this section, we evaluate the generalizability of DiagTune by extending our experiments to different database scales, hardware configurations, and database engines. We use Sysbench for the database and hardware scaling experiments, and TPC-C and TPC-H for the cross-DBMS evaluation.

\subsubsection{Database Scaling}
\label{sec:database_scaling}

To evaluate DiagTune across different database scales, we conduct experiments with dataset sizes of 1~GB, 10~GB, and 50~GB, comparing it against three strong baselines: AgentTune, GPTuner, and DB-BERT. As shown in Figure~\ref{fig:database_scaling}, although the best-found performance declines modestly as the database size grows, DiagTune consistently outperforms all baselines and maintains high performance across all three scales. This is because, as the database scale increases, more frequent cache misses and physical I/O primarily inflate tail latency, whereas throughput remains high due to concurrent execution and hot-page caching.

\subsubsection{Database Engine Generalization}
\label{sec:database_generalization}

To evaluate DiagTune across database engines, we conduct experiments on PostgreSQL 16.15 using the same server as the main MySQL experiments. Applying the same exclusion criteria described in Section~\ref{sec:implementation}, we remove 220 of the 364 configuration parameters retrieved through \texttt{SHOW ALL} and retain 144 performance-related knobs to construct the PostgreSQL tunable knob space. We also collect 71 runtime metrics through SQL queries over PostgreSQL statistics and system views, including \texttt{pg\_stat\_*} and \texttt{pg\_locks}, and through Linux kernel interfaces (\texttt{/proc} and \texttt{/sys}). We then apply the same preprocessing procedure used for MySQL.

Figure~\ref{fig:hardware_dbms_generalization}(a) and (b) present the results. DiagTune achieves the best performance among all evaluated methods on both workloads, obtaining the highest $\mathrm{TPS}/\mathrm{p95}$ on TPC-C and the lowest latency on TPC-H. These results demonstrate that DiagTune's diagnosis-guided tuning approach remains effective on PostgreSQL.

\subsubsection{Hardware Scaling}
\label{sec:hardware_scaling}

Our main experiments use a server with relatively abundant hardware resources. To evaluate DiagTune across different hardware configurations, we conduct experiments on another server equipped with 12 vCPUs, 64~GB of RAM, and a 120~GB SSD. As shown in Figure~\ref{fig:hardware_dbms_generalization}(c), with fewer hardware resources available, DiagTune achieves a lower best-found $\mathrm{TPS}/\mathrm{p95}$ than on the main server, but still outperforms all evaluated baselines. These results indicate that DiagTune can make effective use of the available resources and adapt to different hardware configurations.

\subsection{Effect of Different LLMs}
\label{sec:llm_comparison}

We evaluate DiagTune with DeepSeek-V4.1-Flash~\cite{deepseek_flash}, GPT-6-sol~\cite{gpt6_sol}, GPT-5.6-sol~\cite{gpt56_sol}, and GPT-5.5~\cite{gpt55} on Sysbench. As shown in Figure~\ref{fig:llm_comparison}, all four variants achieve strong and broadly comparable best-found performance, with GPT-5.6-sol and GPT-6-sol ranking first and second, respectively. GPT-5.6-sol requires stronger runtime evidence to establish severe bottlenecks, favoring safer and more interpretable tuning but slowing early exploration. DeepSeek-V4.1-Flash achieves performance similar to GPT-5.5 while reaching its best configuration earlier.

Table~\ref{tab:llm_cost} summarizes the token consumption and monetary costs, including JEV. Because each round aggregates token usage across both the diagnosis and decision stages, input and output token counts vary slightly across backends. DeepSeek-V4.1-Flash incurs the lowest average cost per round of \$0.0079. These results support DeepSeek-V4.1-Flash as our default backend for its favorable cost-effectiveness, while GPT-6-sol offers the best balance between tuning time and performance among the evaluated models.

\subsection{Ablation Study}
\label{sec:ablation}

We compare DiagTune with seven variants on Sysbench to examine the contributions of bottleneck diagnosis, evidence scoring, adaptive bottleneck selection, and tuning history.
\emph{JEV-only selection} selects the resource with the highest current JEV score in each round.
\emph{w/o historical reward} removes the discounted historical reward (term~(b) in Equation~\ref{eq:bottleneck_score}) from adaptive bottleneck selection, while \emph{w/o exploration bonus} removes the exploration bonus (term~(c)).
\emph{Generative LLM judge} replaces JEV with DeepSeek-V4.1-Flash to score the seven structured evidence documents.
\emph{w/o tuning history} removes previous knob adjustments and their measured outcomes from the decision agent's input.
\emph{w/o bottleneck selection} passes all seven specialist reports to the decision agent without first selecting a bottleneck.
\emph{w/o bottleneck diagnosis} bypasses the specialists and passes the preprocessed runtime state and current knob settings directly to the decision agent.

\begin{table*}[t]
    \centering
    \small
    \setlength{\tabcolsep}{7pt}
    \captionsetup{skip=2pt}
    \caption{Tuning performance, time to best, and per-round token usage
    and cost across LLM backends.}
    \label{tab:llm_cost}
    \begin{tabular}{lrrrrr}
        \toprule
        Model
        & Best TPS/p95
        & Time to best (min)
        & Input tokens/round
        & Output tokens/round
        & Cost/round (\$) \\
        \midrule
        DeepSeek-V4.1-Flash & 524.63 & 21.57 & 34,322 & 6,726 & 0.0079 \\
        GPT-6-sol      & 581.45 & 29.08 & 28,517 & 8,540 & 0.1266 \\
        GPT-5.6-sol    & 588.44 & 56.83 & 28,824 & 9,492 & 0.2734 \\
        GPT-5.5        & 527.54 & 23.09 & 28,308 & 5,119 & 0.2556 \\
        \bottomrule
    \end{tabular}
    \par\vspace{-2mm}
\end{table*}

\begin{figure}[t]
    \centering
    \includegraphics[width=0.78\linewidth]
        {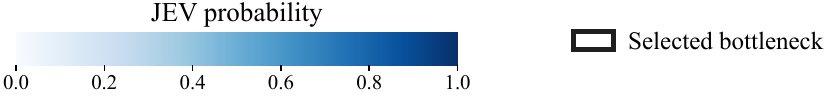}
    \par\vspace{1mm}
    \begin{minipage}[t]{0.49\linewidth}
        \centering
        \includegraphics[width=\linewidth]
            {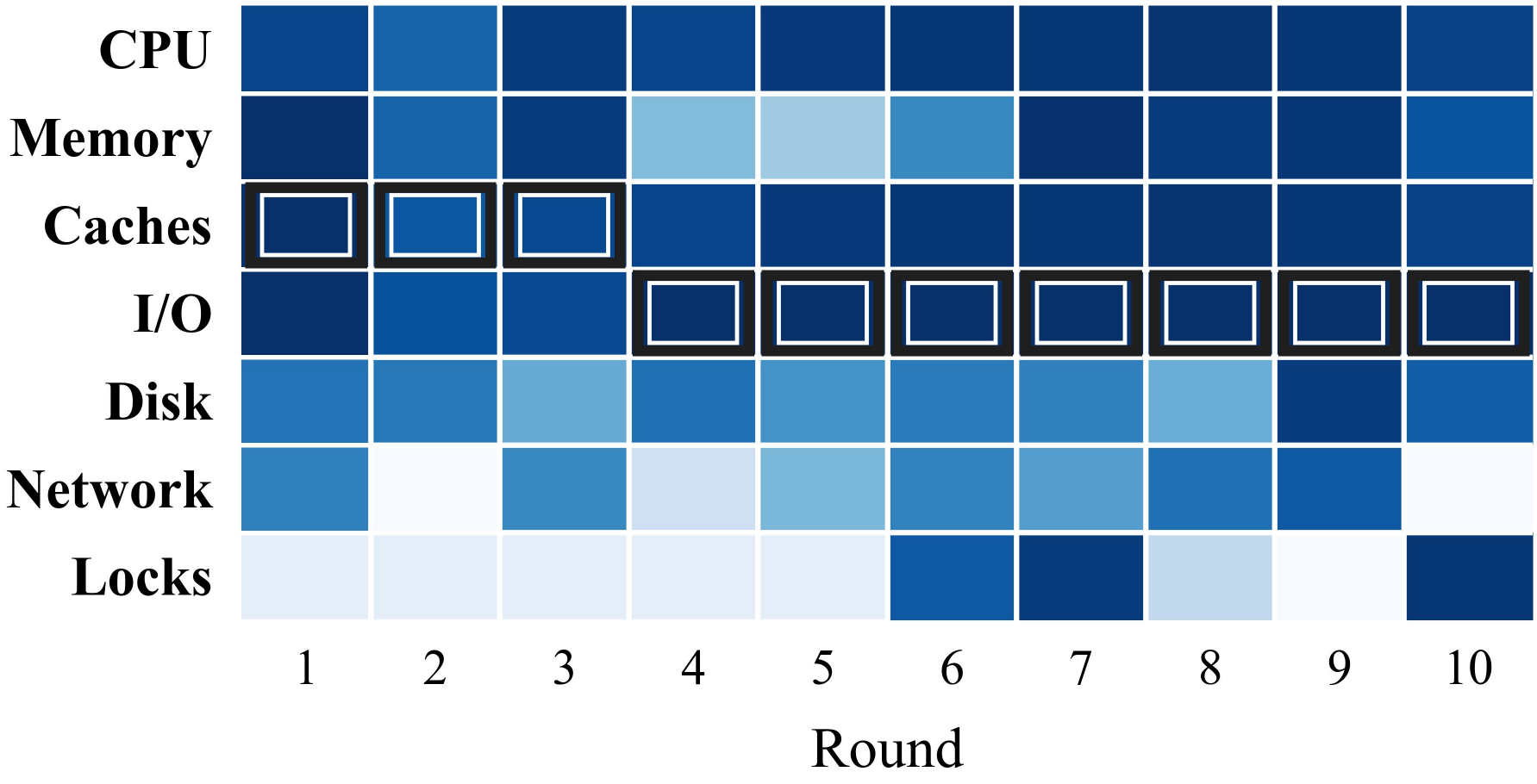}
        \par{\small (a) JEV-only selection}
    \end{minipage}\hfill%
    \begin{minipage}[t]{0.49\linewidth}
        \centering
        \includegraphics[width=\linewidth]
            {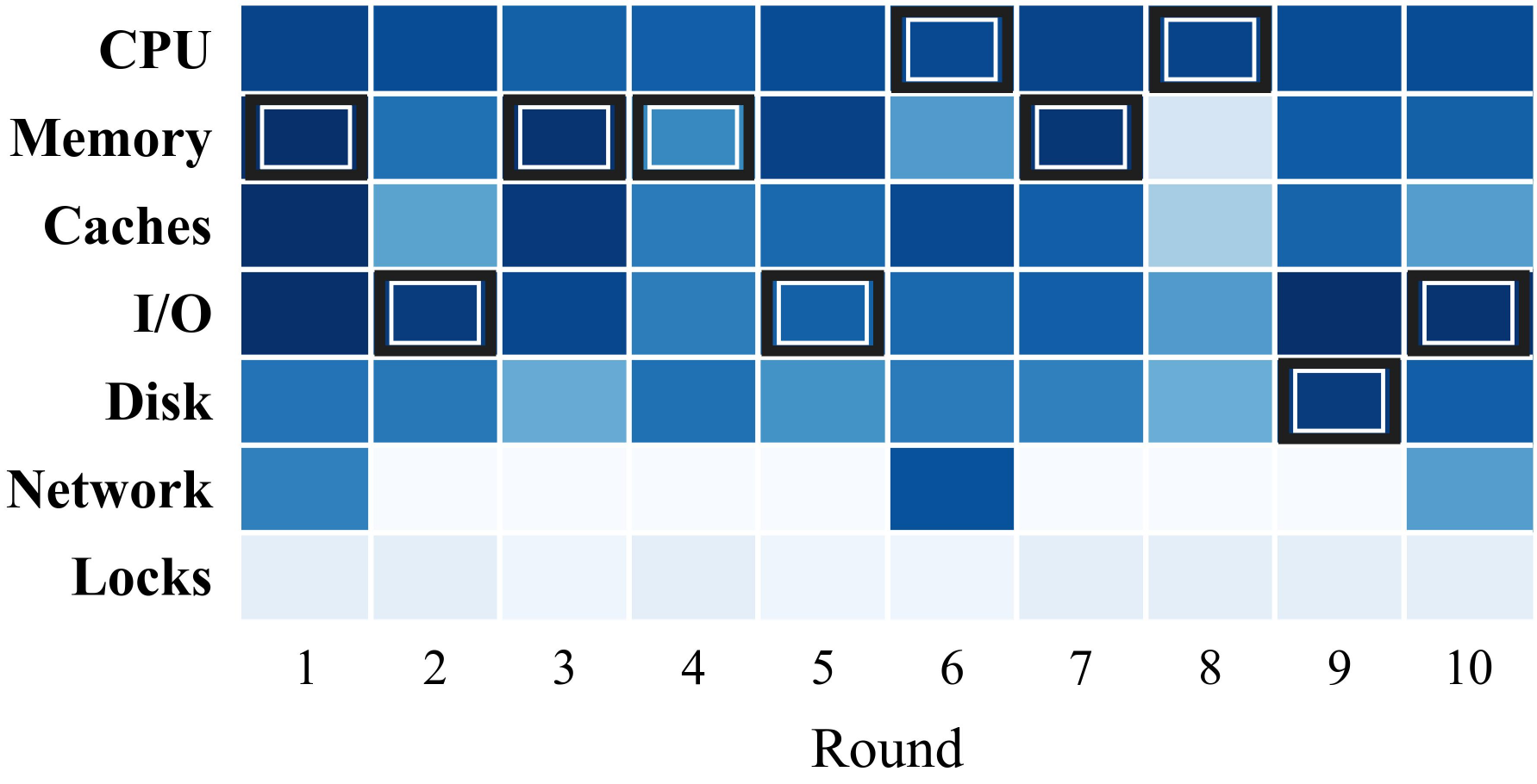}
        \par{\small (b) DiagTune}
    \end{minipage}
    \captionsetup{skip=2pt}
    \caption{JEV scores over the first ten tuning rounds.
    Darker cells indicate higher scores. Outlined cells mark
    the bottleneck selected in each round.}
    \label{fig:ablation_jev_heatmap}
    \par\vspace{-1mm}
\end{figure}

\noindent\textbf{Adaptive bottleneck selection.} DiagTune uses adaptive bottleneck selection to prioritize bottlenecks with remaining tuning potential. \emph{JEV-only selection} always selects the bottleneck with the highest current JEV probability, although the most severe bottleneck may offer little remaining tuning potential. As shown in Figure~\ref{fig:ablation_jev_heatmap}(a), this variant selected Caches in the first three rounds and I/O in every round from 4 to 10. Despite repeated I/O adjustments, the JEV probability for I/O remained near its maximum throughout rounds~4--10, even when coupled resources such as Memory, Caches, or Disk also rose to comparably high scores. Yet none of the I/O adjustments in rounds~8--10 improved on the configuration found in round~7.

The reason is that this I/O bottleneck remained severe, yet had become structurally bound by durability and hardware limits rather than misconfigured I/O knobs. Once the buffer pool absorbed most reads, the remaining I/O pressure was dominated by mandatory durable writes from the write-intensive workload, including redo-log synchronization, doublewrite protection, and continuous dirty-page writeback. Earlier rounds had already tuned the primary I/O levers in this space, such as flush budgets, write concurrency, dirty-page thresholds, redo buffering, and doublewrite batching. Because strict ACID compliance prohibits relaxing commit durability or bypassing the redo and doublewrite paths, further I/O knob changes can only reschedule when writes are issued, resize internal queues, or regroup write batches. They cannot reduce the total volume of mandatory durable writes or increase the SSD's physical bandwidth and fsync throughput. Truly eliminating this residual I/O floor would require interventions outside the tunable knob space, such as upgrading storage hardware, striping data across multiple devices, or reducing write intensity at the application level. Within the tunable knob space, further performance gains must instead come from alleviating bottlenecks in other resource categories, such as memory management or CPU execution overhead. Because \emph{JEV-only selection} ranks bottleneck severity rather than remaining tuning potential, this persistent I/O pressure keeps I/O at the top of the ranking even after I/O-specific tuning has been exhausted.

\begin{table}[t]
    \centering
    \captionsetup{skip=2pt}
    \caption{Ablation results on Sysbench.}
    \label{tab:ablation}
    \small
    \setlength{\tabcolsep}{4pt}
    \begin{tabular}{@{}lrr@{}}
        \toprule
        Variant & Best TPS/p95 & \shortstack[r]{Time to best (min)} \\
        \midrule
        DiagTune                 & \textbf{524.63} & 22 \\
        JEV-only selection       & 496.99 & 28 \\
        w/o historical reward    & 517.86 & 67 \\
        w/o exploration bonus    & 483.81 & 13 \\
        Generative LLM judge           & 521.84 & 26 \\
        w/o tuning history       & 502.54 & 41 \\
        w/o bottleneck selection & 481.74 & 24 \\
        w/o bottleneck diagnosis & 473.65 & 24 \\
        \bottomrule
    \end{tabular}
    \par\vspace{-3mm}
\end{table}

Figure~\ref{fig:ablation_jev_heatmap}(b) shows how DiagTune adapts its bottleneck selections over successive rounds. In the first round, JEV assessed several resources as severe bottlenecks. DiagTune selected Memory, which had the same JEV score as Caches. The cells in panel~(a) are generally darker than those in panel~(b), indicating higher overall bottleneck severity under \emph{JEV-only selection}. When adjustments to one resource yield little additional benefit, DiagTune can shift its focus to another resource with greater tuning potential. An adjustment can also affect the assessed severity of other bottlenecks. For example, after DiagTune targeted Memory in round~7, the JEV scores for Memory, Caches, and I/O all decreased in round~8. By reassessing all seven resources after each adjustment, DiagTune accounts for these changes when choosing its next bottleneck. As shown in Table~\ref{tab:ablation}, DiagTune reached its best TPS/p95 of 524.63 in 22 minutes, whereas \emph{JEV-only selection} stalled at a lower best score of 496.99 after 28 minutes, with subsequent rounds repeatedly targeting the same severe bottleneck without further gains.

To further isolate the roles of the two feedback terms in Equation~\ref{eq:bottleneck_score}, we remove the exploration bonus (term~(c)) and the discounted historical reward (term~(b)) individually.
Removing the exploration bonus (\emph{w/o exploration bonus}) leaves selection driven solely by JEV severity and discounted historical reward. Once an initial adjustment improves performance, the historical reward term keeps the selector fixated on that same resource category (typically the one chosen in the first round) and prevents it from exploring other bottlenecks once that resource no longer yields improvements. As a result, it stalls early at a $\mathrm{TPS}/\mathrm{p95}$ of 483.81 in 13 minutes.
Conversely, removing the discounted historical reward (\emph{w/o historical reward}) deprives the selector of feedback from observed performance changes. Without historical reward to distinguish productive adjustments from unproductive ones, selection degrades toward visit-count-driven exploration: it shifts away from productive bottlenecks after an initial improvement, repeatedly selects under-visited categories even when their JEV evidence is weaker, and wastes substantial time generating low-performing configurations. Although this broader exploration eventually reaches a $\mathrm{TPS}/\mathrm{p95}$ of 517.86, it requires 67 minutes---more than 3$\times$ longer than DiagTune. Together, these results confirm that discounted historical reward anchors selection to effective tuning directions while the exploration bonus prevents premature fixation on a single bottleneck.

\noindent\textbf{Evidence scoring.} To test whether DiagTune depends on a specific judgment model, we replace JEV with DeepSeek-V4.1-Flash (\textit{Generative LLM judge}) to score the seven evidence documents. Because each document already distills concrete runtime metrics and limiting mechanisms, severity assessment is well-defined, enabling both models to produce reliable scores. Consequently, \textit{Generative LLM judge} achieves comparable best-found performance (521.84 vs.\ 524.63) and convergence time (26 vs.\ 22 minutes; Table~\ref{tab:ablation}), identifying similar dominant bottlenecks across stages. JEV's advantage lies in efficiency: it averages 0.44~s per round and \$0.003 per session, whereas DeepSeek-V4.1-Flash requires 2.66~s per round (over $6\times$ slower) and \$0.013 (nearly $4\times$ higher cost).

\noindent\textbf{Tuning history.} Tuning history records the configurations evaluated in earlier rounds and their measured performance, allowing the decision agent to build on successful adjustments and avoid revisiting configurations that performed poorly. In the \emph{w/o tuning history} variant, the agent receives the current bottleneck diagnosis without a record of which adjustments it has already tried or how they affected performance. It may therefore spend additional rounds retrying low-performing configurations or miss opportunities to refine promising ones. As shown in Table~\ref{tab:ablation}, \emph{w/o tuning history} reaches its best TPS/p95 of 502.54 after 41 minutes, while DiagTune reaches 524.63 in 22 minutes.

\noindent\textbf{Bottleneck selection.} The \emph{w/o bottleneck selection} variant passes all seven specialist reports to the decision agent at once. The agent receives a mix of resource-specific symptoms and suggested knob changes with no clear indication of which issue takes priority. Without that focus, the agent can fail to identify the primary bottleneck in the current round, which hinders its tuning efforts. By contrast, DiagTune selects one bottleneck to guide each recommendation and reassesses the remaining bottlenecks after evaluating the adjustment. As shown in Table~\ref{tab:ablation}, \emph{w/o bottleneck selection} reaches a best TPS/p95 of 481.74 in 24 minutes.

\noindent\textbf{Bottleneck diagnosis.} The \emph{w/o bottleneck diagnosis} variant further removes all seven specialist agents and passes the preprocessed runtime state and current knob settings directly to the decision agent. Without resource-specific analysis of the runtime state, the decision agent receives no evidence documents that connect observed symptoms to their likely causes and relevant knobs. It must infer these connections from the metrics alone, making it harder to diagnose the bottleneck and choose an effective adjustment. As shown in Table~\ref{tab:ablation}, removing the specialist agents further reduces the best TPS/p95 from 481.74 with \emph{w/o bottleneck selection} to 473.65 with \emph{w/o bottleneck diagnosis}.

Overall, DiagTune achieves the best trade-off between final performance and convergence speed across all variants, confirming that structured diagnosis, adaptive selection, tuning history, and lightweight JEV scoring each play a distinct, complementary role.

\subsection{Parameter Sensitivity}
\label{sec:parameter_sensitivity}

We study how the discount factor $\gamma$ affects convergence on the four OLTP workloads (YCSB, Smallbank, Sysbench, and TPC-C) by varying $\gamma \in \{0.6, 0.7, 0.8, 0.9, 1.0\}$ while keeping all other settings fixed. Across these values, DiagTune achieves similar final performance (varying within 3\% across the four workloads); the primary difference lies in tuning time. We therefore focus on convergence time, measured as the elapsed time until DiagTune first reaches 95\% of its final performance gain over the default configuration.

\begin{figure}[H]
    \centering
    \includegraphics[width=0.6\linewidth]{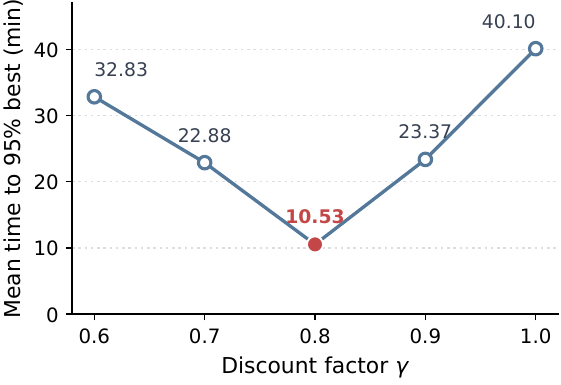}
    \captionsetup{skip=1pt}
    \caption{Effect of $\gamma$ on average convergence time.}
    \label{fig:gamma_sensitivity}
    \par\vspace{-2mm}
\end{figure}

\begin{figure*}[t]
    \centering
    \includegraphics[width=\textwidth]{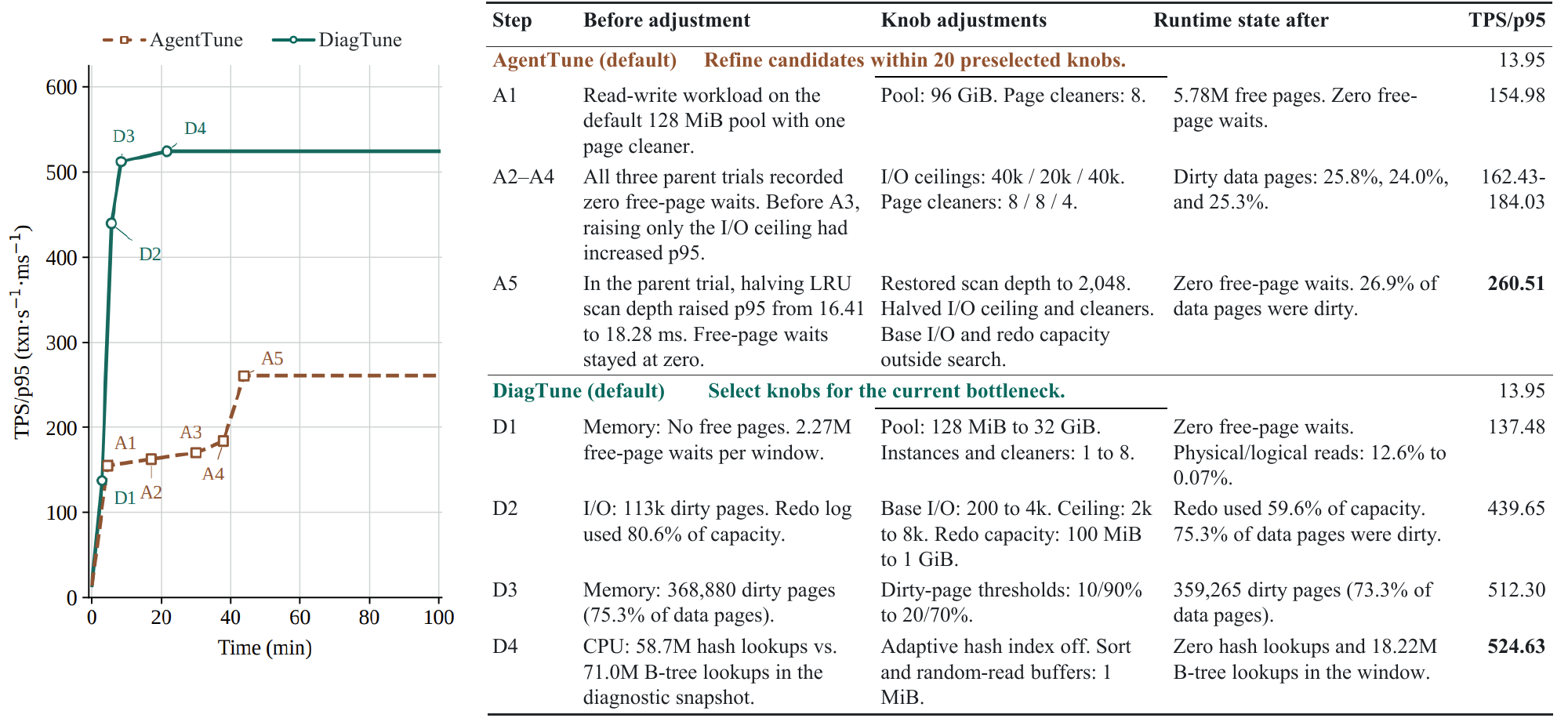}
    \captionsetup{skip=2pt}
    \caption{Key tuning decisions on Sysbench. D1--D4 and A1--A5 mark successive improvements in the best-so-far score for DiagTune and AgentTune, respectively.}
    \label{fig:case_sysbench_paths}
    \par\vspace{-2mm}
\end{figure*}

Figure~\ref{fig:gamma_sensitivity} shows that the mean convergence time across the four workloads is lowest at $\gamma=0.8$ (10.53 minutes) and increases as $\gamma$ moves toward either 0.6 or 1.0.
At $\gamma=1$, equal weighting allows early improvements to keep a bottleneck highly ranked even after its tuning potential declines; DiagTune may therefore spend extra rounds on it before subsequent non-improving rounds lower its historical average, delaying the switch to more promising bottlenecks.
Conversely, at smaller $\gamma$ values (e.g., 0.6), heavy discounting makes the historical average overly sensitive to recent outcomes, so a single non-improving round can prompt DiagTune to prematurely leave a bottleneck that still has tuning potential, incurring extra exploration time before returning to it.
We therefore adopt $\gamma=0.8$ as the default.

\subsection{Execution Time Details of DiagTune}
\label{sec:per_round_tuning_time}

To quantify the per-round time breakdown, we measure its average duration across the four OLTP workloads (YCSB, Smallbank, Sysbench, and TPC-C), which averages 144.4\,s across five stages: (1)~\textbf{workload evaluation} (122.9\,s, including the 120\,s run and benchmark overhead), (2)~\textbf{parallel bottleneck diagnosis} across the seven specialist agents (8.3\,s), (3)~\textbf{JEV evidence scoring} (0.48\,s), (4)~\textbf{configuration recommendation} by the decision agent (6.0\,s), and (5)~\textbf{configuration deployment} via dynamic updates or restarts (6.7\,s). Overall, workload evaluation dominates each round (85.1\%), while the entire LLM and JEV pipeline adds only 14.8\,s (10.2\%).

\subsection{Case Study}
\label{sec:case_study}

To understand why DiagTune finds a higher-performing configuration, we compare its tuning path with AgentTune's on the Sysbench workload in MySQL. We examine how the two methods choose which knobs to adjust and where their tuning paths diverge.

\subsubsection{Knob Selection}

AgentTune selects a workload-specific knob subset before tuning and uses performance feedback to refine configurations within that subset~\cite{agenttune}. In this run, it retained 20 knobs out of the 186 eligible knobs. Although this subset included buffer-pool and flushing controls such as \path|innodb_buffer_pool_size|, \path|innodb_page_cleaners|, and \path|innodb_io_capacity_max|, it omitted 6 of the 11 knobs that ultimately contributed to DiagTune's best configuration: pool concurrency (\path|innodb_buffer_pool_instances|), write-path capacity (\path|innodb_io_capacity| and \path|innodb_redo_log_capacity|), and CPU/session-level controls (\path|innodb_adaptive_hash_index|, \path|sort_buffer_size|, and \path|read_rnd_buffer_size|). In contrast, DiagTune chooses knobs dynamically during tuning. In each round, it reassesses the runtime state, selects a bottleneck using the current diagnosis and feedback from previous adjustments, and draws on the full eligible knob space to address the inferred cause.

\subsubsection{Tuning Paths on Sysbench}

Figure~\ref{fig:case_sysbench_paths} highlights the configurations that improved each tuner's best TPS/p95. Both methods eliminated waits for free buffer pool pages in their first trial, with AgentTune initially achieving a higher score than DiagTune (154.98 versus 137.48). Their tuning paths diverged after this initial memory pressure subsided.

\noindent\textbf{AgentTune.}
AgentTune initially enlarged the buffer pool to 96\,GiB and increased page cleaners to eight (A1), and then explored I/O ceilings as high as 40,000 while varying the cleaner count. Its best configuration used a ceiling of 20,000 and four cleaners, reaching 260.51 TPS/p95 in 43.8 minutes (A5). Because its preselected subset excluded \texttt{innodb\_io\_capacity} and \texttt{innodb\_redo\_log\_capacity}, both knobs remained at their default values throughout the search, preventing AgentTune from relieving the write-path pressure exposed after cache misses disappeared.

\noindent\textbf{DiagTune.}
First targeting Memory, DiagTune enlarged the buffer pool to 32\,GiB and increased \texttt{innodb\_buffer\_pool\_instances} and \texttt{innodb\_page\_cleaners} (D1). Although physical reads fell to 0.07\% of logical reads, approximately 113,000 pages were dirty and the redo log occupied 80.6\% of its capacity. These observations led DiagTune to select I/O and target the write path, raising \texttt{innodb\_io\_capacity} from 200 to 4,000, \texttt{innodb\_io\_capacity\_max} from 2,000 to 8,000, and \texttt{innodb\_redo\_log\_capacity} from 100\,MiB to 1\,GiB (D2). Redo occupancy fell to 59.6\% of the enlarged capacity, and TPS/p95 rose from 137.48 to 439.65 in the first 5.6 minutes. With 75.3\% of data pages still dirty, DiagTune revisited Memory and adjusted the dirty-page flushing thresholds while retaining the 32\,GiB buffer pool, raising TPS/p95 to 512.30 (D3). After further redo adjustments yielded no gain, it turned to CPU and disabled \texttt{innodb\_adaptive\_hash\_index} while enlarging \texttt{sort\_buffer\_size} and \texttt{read\_rnd\_buffer\_size} to 1\,MiB (all outside AgentTune's subset), reaching 524.63 TPS/p95 in 21.57 minutes (D4).

Overall, AgentTune used performance feedback to refine configurations within the predetermined knob subset, which left database performance suboptimal. In contrast, DiagTune reassessed bottlenecks in each round, pivoting to write-path pressure once free-page waits disappeared and unlocking the largest performance gain in this run.

\section{Related Work}
\label{sec:related}

Automatic DBMS tuning aims to identify high-performing configurations with a limited number of costly workload evaluations. Existing approaches broadly fall into two categories: search- and learning-based tuning~\cite{ansel2014opentuner,chen2010experience,weikum1994comfort,smac,tan2019ibtune,wang2021udo,zhang2023efficient} and language-model-assisted tuning~\cite{dbbert,gptuner,agenttune}.

\textbf{\textit{Search- and learning-based tuning.}}
Early automated tuners use heuristic search, such as BestConfig~\cite{bestconfig}, to sample the knob space and refine promising configurations. Subsequent work applies Bayesian optimization or reinforcement learning. iTuned~\cite{ituned} uses Bayesian optimization with Gaussian processes to guide configuration selection, LlamaTune~\cite{llamatune} reduces knob-space dimensionality to accelerate Bayesian optimization, and OtterTune and ResTune~\cite{ottertune,restune} reuse observations from prior workloads to improve its sample efficiency. Meanwhile, CDBTune~\cite{cdbtune} and QTune~\cite{qtune} use reinforcement learning to train tuning policies from database state and query characteristics, while HUNTER~\cite{hunter} warm-starts reinforcement learning with genetic-algorithm samples. However, learning effective models or policies purely from execution feedback still requires numerous costly workload evaluations.

\textbf{\textit{Language-model-assisted tuning.}}
Recent methods leverage language models to incorporate tuning knowledge from DBMS manuals and community discussions. DB-BERT~\cite{dbbert} extracts textual hints and adapts them via reinforcement learning. GPTuner~\cite{gptuner} uses LLMs to select relevant knobs and refine value ranges before applying coarse-to-fine Bayesian optimization. AgentTune~\cite{agenttune} extends LLM agents to configuration recommendation, refining candidates via tree search within a preselected knob subset and pruned ranges.


\section{Conclusion}
\label{sec:conclusion}
This paper introduces DiagTune, an agentic database configuration tuning framework that follows a diagnose-before-you-tune principle to iteratively diagnose and alleviate resource bottlenecks. Extensive experiments across diverse workloads, DBMSs, hardware configurations, and database scales demonstrate the effectiveness and efficiency of DiagTune, showing that it consistently outperforms existing state-of-the-art approaches.


\bibliographystyle{ACM-Reference-Format}
\bibliography{sample}

\end{document}